# Handedness-odd photoinjection from coherent phonon rotation in $BaTiO_3$

C. Pereyra Huelmo[1]*, Marc E. Segovia[2], Ricardo Faccio[3], and Federico Iribarne[1]

[1]Área Matemática, DETEMA, Facultad de Química, Universidad de la República, 11800 Montevideo, Uruguay

[2]Computational Chemistry and Biology Group, DETEMA, Facultad de Química, Universidad de la República, 11800 Montevideo, Uruguay

[3]Área Física, DETEMA, Facultad de Química, Universidad de la República, 11800 Montevideo, Uruguay

*Corresponding author. Email: cpereyra@fq.edu.uy

Imagine the same ions traversing their orbits forward and then backward: both motions visit the same atomic configurations. We show from first principles that, in ferroelectric $BaTiO_3$, the photocurrent generated by linearly polarized light nevertheless tells the two motions apart. The difference arises from interference between optical transitions assisted by the two rotating modes and has the symmetry of an injection current. Comparing the photocurrents for opposite ionic rotations offers a way to isolate it from the background bulk photovoltaic response.

The bulk photovoltaic effect converts light into a direct current in a homogeneous material with broken inversion symmetry. Ferroelectric $BaTiO_3$ is a benchmark for this response. Its photocurrent was measured in single crystals [1], and first-principles calculations later reproduced its dependence on photon energy and light polarization through the shift-current mechanism [2]. Two contributions are relevant here: the shift current, which corresponds to a real-space displacement of electronic charge during optical excitation, and the ballistic current, which arises when photocarriers with opposite velocities are generated in unequal numbers [3, 4]. In $BaTiO_3$, electron–phonon scattering creates such an imbalance, the resulting ballistic current being comparable in magnitude to the shift current [4]. A real-time model calculation identified a ballistic current generated by optical phonon modes in a ferroelectric [5].

A coherently driven lattice offers an additional control parameter, the relative phase between the driven modes. Terahertz excitation of the soft phonon mode in $BaTiO_3$ was reported to generate a photocurrent attributed to a phonon-driven shift current [6]. When two vibrational patterns are driven at a common frequency, a quarter cycle apart, the ions trace closed trajectories. Such a motion carries angular momentum [7, 8], placing circularly polarized zone-center phonons of a three-dimensional crystal in the class of achiral axial phonons defined by Juraschek *et al.* [9]. Reversing the phase lag flips the sense of rotation and the angular momentum, thereby generating a magnetic moment [8]. In $BaTiO_3$, electric-field switching of momentum-dependent phonon chirality was achieved [10].

In the electric-dipole response of a time-reversal-invariant crystal without scattering, linearly polarized light produces only a shift current, and the usual injection mechanism needs circularly polarized light. This distinction disappears when time-reversal symmetry is broken [11]. Shi and Zhou predicted that a coherent phonon can produce a directional photocurrent in centrosymmetric materials, with charge injection under circularly polarized light [12]. They considered a single mode oscillating along a fixed direction, with the electrons following the instantaneous atomic positions. Circularly polarized coherent phonons have been treated with Floquet theory to study band topology [13], without optical carrier injection. Yao and Murakami showed with a tight-binding model that the circular motion of the atoms in a helical crystal induces a current without optical excitation, with a finite time average in the metallic phase [14].

In this work, we calculate from first principles how a coherent axial phonon changes the bulk photovoltaic response of ferroelectric $BaTiO_3$ under a linearly polarized probe. We call handedness the sense of rotation of the phonon. A rotating lattice breaks time-reversal symmetry. Time reversal maps the excitation at momentum $\mathbf{k}$ for one handedness onto that at $-\mathbf{k}$ for the opposite one, so a single handedness no longer imposes equal rates at the two momenta. The ionic rotation thus plays the role of the circular polarization of the light and allows an injection current in this geometry. The response contains contributions even and odd under reversal of the handedness. The odd contribution requires the motion itself and is the subject of this Letter. To the best of our knowledge, neither the effect of phonon handedness on the ballistic current nor the use of the relative phase between two coherently driven patterns to reverse a charge current at fixed probe polarization has been hitherto reported.

We drive two nearly degenerate zone-center modes, with Cartesian displacement patterns $\mathbf{e}_{10,\kappa}$ and $\mathbf{e}_{11,\kappa}$, at a common frequency and with a quarter-cycle phase lag [Fig. 1(d)]:

$$\mathbf{R}_{\kappa}(t; g) = \mathbf{R}_{\kappa,0} + A\left[\mathbf{e}_{10,\kappa}\cos(\Omega t) + g\,\mathbf{e}_{11,\kappa}\sin(\Omega t)\right], \quad g = \pm 1, \qquad (1)$$

where $\kappa$ labels the atoms and $g$ selects the sense in which the trajectory is traversed. For a relative phase $\phi$ and independent pattern amplitudes, the displacement is $A_{10}\,\mathbf{e}_{10,\kappa}\cos(\Omega t) + A_{11}\,\mathbf{e}_{11,\kappa}\cos(\Omega t - \phi)$. Equation (1) is the case $A_{10} = A_{11} = A$ and $\phi = g\,90°$. Following the definition of Zhang and Niu [7], the vibrational angular momentum per cell reads

$$\mathbf{J}_{ph} = \sum_{\kappa} M_{\kappa}\ \mathbf{u}_{\kappa} \times \dot{\mathbf{u}}_{\kappa} = A_{10}A_{11}\sin\phi\ \Omega \sum_{\kappa} M_{\kappa}\ \mathbf{e}_{10,\kappa} \times \mathbf{e}_{11,\kappa}, \qquad (2)$$

with $\mathbf{u}_{\kappa} = \mathbf{R}_{\kappa} - \mathbf{R}_{\kappa,0}$ and $M_{\kappa}$ the atomic masses. Its value is constant in time. We call handedness-odd the part of a response that changes sign under $\phi \rightarrow -\phi$. For the circular trajectory this is the part odd in $g$. For these modes and to leading order in the two pattern amplitudes, the handedness-odd response and the phonon angular momentum share the factor $A_{10}A_{11}\sin\phi$. The two senses of rotation visit the same configurations in opposite order. Any cycle average that depends only on the instantaneous configuration is therefore unchanged by the reversal, and a handedness-odd response can only come from the motion.

With these two patterns, $\mathbf{J}_{ph}$ lies along the $[1\bar{1}0]$ axis, perpendicular to the polarization direction. First-principles calculations predict that, in the rhombohedral phase, the phonon angular momentum averaged over the Brillouin zone is about twice as large perpendicular to the polar axis as along it [15]. Circular motion of polar modes can be driven by circularly polarized terahertz fields [16]. Here, Eq. (1) is taken as the prescribed ionic motion.

Both displacement patterns are even under the mirror that exchanges $x$ and $y$ and has its normal along $[1\bar{1}0]$. The prescribed ionic motion preserves this mirror at all times for either handedness. The probe is linearly polarized along the mirror normal. This reflection reverses the probe field and leaves the quadratic optical response invariant. The allowed current therefore lies in the plane spanned by [110] and $z$.

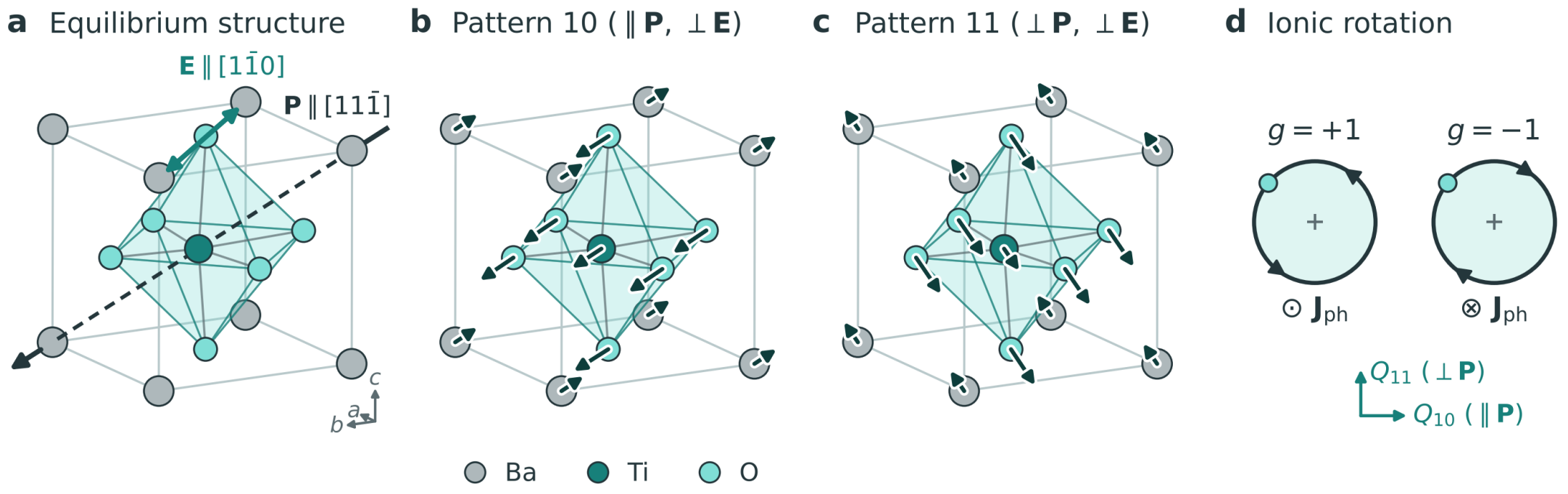

FIG. 1. Prescribed ionic rotation in ferroelectric $BaTiO_3$. (a) Relaxed structure. The dashed line represents the polarization axis P $\parallel [11\bar{1}]$ and the double arrow the probe polarization E $\parallel [1\bar{1}0]$. (b, c) Zone-center displacement patterns 10 ($\parallel$ P) and 11 ($\perp$ P), enlarged by a factor of 400 for a maximum ionic displacement of 0.002 Å. (d) Trajectories in the ($Q_{10}$, $Q_{11}$) plane for $g = \pm 1$, with $\odot$ and $\otimes$ indicating opposite directions of $\mathbf{J}_{ph}$.

Within an active space of bands around the gap, and to first order in the displacement, the electronic Hamiltonian and the optical operator for the probe polarization take the form

$$H_{\mathbf{k}}(t;g) = H_{0,\mathbf{k}} + A[D_{10}(\mathbf{k})\cos(\Omega t) + g\, D_{11}(\mathbf{k})\sin(\Omega t)], \qquad (3)$$

$$O_{\mathbf{k}}(t;g) = O_{0,\mathbf{k}} + A[O'_{10}(\mathbf{k})\cos(\Omega t) + g\, O'_{11}(\mathbf{k})\sin(\Omega t)]. \qquad (4)$$

Here $D_\nu$ is the electron–phonon vertex of pattern $\nu$, and $O'_\nu$ is the derivative of the optical operator with respect to its amplitude. Equation (4) adds a second coupling, the dependence of the optical operator on the displacements. This optical vertex contributes to the response at order $A^2$, the same order as two electron–phonon vertices. Both vertices are evaluated in the projector augmented-wave (PAW) method [17, 18].

The origin of the handedness-odd response can be identified from Eqs. (3) and (4). A sideband $s = \pm 1$ is a transition in which one quantum $\hbar\Omega$ is exchanged with the lattice. To first order in the displacements, let $\beta_{\nu s}^{cv}(\mathbf{k})$ denote the optical transition amplitude per unit displacement associated with pattern $\nu$ in sideband $s$. It includes the explicit modulation of the optical operator and the electron–phonon-induced mixing of the initial and final states. Interference between the two patterns produces a handedness-odd contribution to the transition rate,

$$r_s^{odd}(\mathbf{k}) \propto -s\, A_{10}A_{11}\sin\phi\ \mathrm{Im}\left[\left(\beta_{10,s}^{cv}\right)^{*}\beta_{11,s}^{cv}\right], \qquad (5)$$

for $Q_{11} = A_{11}\cos(\Omega t - \phi)$. Time reversal makes this contribution odd in $\mathbf{k}$. The factor $-s$ gives the two sidebands opposite signs. Their coefficients and spectral weights differ, which allows a net handedness-odd rate at fixed $\mathbf{k}$. The full calculation goes beyond first order. We diagonalize the Hamiltonian of Eq. (3) in the extended Floquet space, which yields the quasienergies $\epsilon^F$ and the Floquet states.

An imbalance of the rates becomes a current once each transition is weighted by the velocities of the carriers that it creates. The photocarriers are described by their density matrix in the basis of Floquet states. We adopt a constant relaxation time $\tau_0$ for both populations and coherences. In addition, we consider 2 fs, motivated by a first-principles estimate for tetragonal $BaTiO_3$ [4], and 10 fs to explore slower electronic relaxation. With the source expanded in harmonics, $G(t) = \sum_\ell G^{(\ell)}\, e^{-i\ell\Omega t}$, the stationary density matrix is

$$\rho_{ab}^{(\ell)} = \frac{\tau_0\, G_{ab}^{(\ell)}}{1 + i(\epsilon_a^F - \epsilon_b^F - \ell\hbar\Omega)\tau_0/\hbar}, \qquad (6)$$

where $a$ and $b$ label Floquet states of the same manifold. The sources are $G_c = \mathcal{A}\mathcal{A}^\dagger$ for the electrons and $G_h = \mathcal{A}^\dagger\mathcal{A}$ for the holes, where $\mathcal{A}(t)$ is the matrix of optical amplitudes from the valence to the conduction manifold [18]. At each wave vector, the current averaged over a period is

$$\bar{J}_d = \sum_{\ell} \mathrm{Tr}\left[ v_{d,c}^{(-\ell)} \rho_c^{(\ell)} - v_{d,v}^{(-\ell)} \rho_h^{(\ell)} \right], \qquad (7)$$

where $\rho_h$ is the depletion of the valence manifold and $d$ is a Cartesian direction. The integrated response is its average over the Brillouin zone, with physical prefactors restored only for the current estimate [18]. Time reversal relates the harmonics at $(\mathbf{k}, g)$ and $(-\mathbf{k}, -g)$, with equal quasienergies. The handedness-odd response summed over a pair $\pm\mathbf{k}$ then contains only the real part of the weight in Eq. (6) [18],

$$\mathrm{Re}\, W_{ab}^{(\ell)} = \frac{\tau_0}{1 + [(\epsilon_a^F - \epsilon_b^F - \ell\hbar\Omega)\tau_0/\hbar]^2}. \qquad (8)$$

For each time-reversed pair, the terms proportional to $\mathrm{Re}\, W$ contribute equally at $\mathbf{k}$ and $-\mathbf{k}$. In the integrated response, cancellation therefore occurs between distinct pairs. We verified these relations numerically at the sampled wave vectors [18]. We report the handedness-odd photoinjection response $\mathcal{I}_{odd} = \bar{J}_{odd}/\tau_0$, the injection rate that carrier momentum relaxation converts into the steady-state ballistic photocurrent. With the optical and velocity operators in the $i\nabla$ convention and a normalized probe line shape, its units are $\text{Å}^{-3}$ $\text{eV}^{-1}$.

Density functional theory calculations were performed with VASP [30, 31] using the PAW method [32, 33] and the PBEsol functional [34], without spin–orbit coupling. Relaxing the five-atom cell gives a nearly rhombohedral structure with polar axis $[11\bar{1}]$, which corresponds to the ground state of BaTiO3 below 183 K [35].

For this phase, the PBEsol geometry gives a Raman spectrum in satisfactory agreement with experiment [36]. Bands 12–25 form the active space, nine of them occupied and five empty. The two modes have frequencies of 5.20 and 5.13 THz and are driven at a common frequency of 5.16 THz ($\hbar\Omega \simeq 21.34$ meV). The amplitude of a pattern is its largest atomic displacement. The probe is linearly polarized along $[1\bar{1}0]$, perpendicular to the polar axis, with a Gaussian broadening $\sigma = 0.08$ eV. The Floquet states at each $\mathbf{k}$ are identified by continuation in amplitude (End Matter).

Figure 2 shows the integrated response $\mathcal{I}_{odd}$ for $A = 0.020$ Å and $\tau_0 = 10$ fs on the $16 \times 16 \times 16$, $20 \times 20 \times 20$ and $24 \times 24 \times 24$ PAW meshes. The spectrum has a lobe between 3.46 and 3.72 eV in which both components are negative on the three meshes. We use 3.50 eV as the common probe energy for the momentum maps and the amplitude and phase scans. This energy lies within the lobe, 0.84 eV above the direct PBEsol gap at $\Gamma$. There, the $[110]$ component is $-1.06 \times 10^{-6}$, $-1.02 \times 10^{-6}$ and $-1.06 \times 10^{-6}$ $Å^{-3}$ $eV^{-1}$ on the three meshes, which agree within 5 %. The $z$ component is negative on all three, with values of $-1.06 \times 10^{-6}$, $-0.65 \times 10^{-6}$ and $-0.59 \times 10^{-6}$ $Å^{-3}$ $eV^{-1}$.

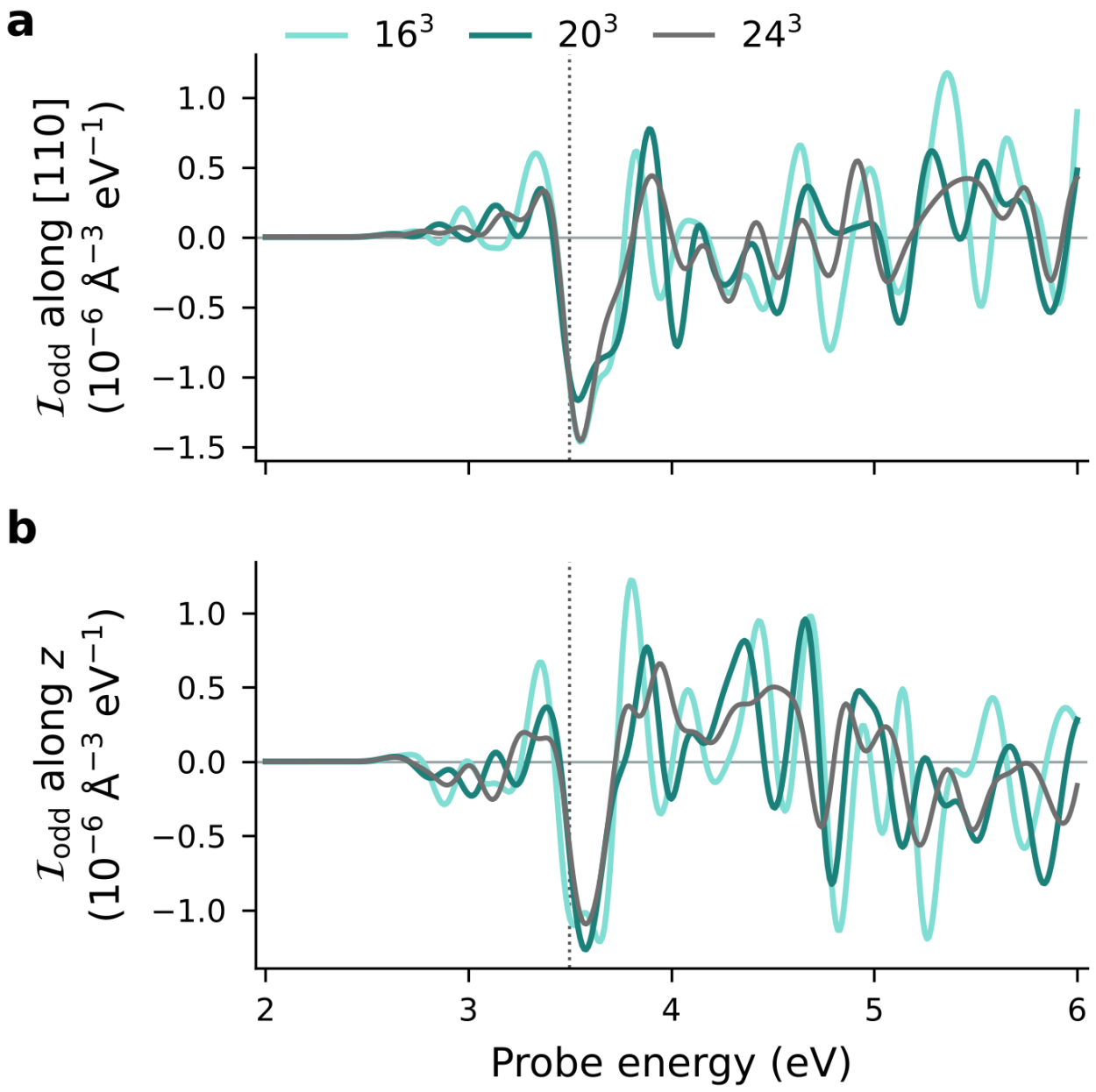

FIG. 2. Handedness-odd photoinjection response as a function of probe energy on the $16 \times 16 \times 16$, $20 \times 20 \times 20$ and $24 \times 24 \times 24$ PAW meshes for an amplitude of 0.020 Å and a relaxation time of 10 fs. (a) [110] and (b) $z$ components. The dotted line marks the probe energy of 3.50 eV.

Denser meshes are accessible with direct PAW energies and Wannier-interpolated operators [37]. At $24 \times 24 \times 24$, this combination reproduces the direct PAW response to within 1 % for $\tau_0 = 10$ fs [18]. Between the $40 \times 40 \times 40$ and $60 \times 60 \times 60$ grids, the response changes by 1.2 % along $[110]$ and by 1.5 % along $z$. On the $60 \times 60 \times 120$ mesh it is $-0.95 \times 10^{-6}$ and $-0.78 \times 10^{-6}$ $Å^{-3}$ $eV^{-1}$, respectively. At 10 fs, both components remain negative for all samplings. At 2 fs, the $z$ component is negative on the $40 \times 40 \times 40$, $60 \times 60 \times 60$ and $60 \times 60 \times 120$ sets. On the densest mesh, both components keep their sign and grow monotonically in magnitude between 0.5 and 20 fs. A half-step transverse shift of this mesh changes the response by less than 0.3 % at 2 and 10 fs [18].

Figure 3 resolves the response at 3.50 eV in momentum space on the $24 \times 24 \times 24$ mesh. The region around Γ with $|\mathbf{k}| \leq 0.30$ (fractional coordinates) contains 11 % of the mesh points and accounts for the $[110]$ component to within 0.3 %. In this region, transitions from valence bands 17–20 to conduction bands 21–23 carry 99.5 % of the equilibrium optical weight [18]. Both signs are present: in the map of Fig. 3(a), the positive and negative contributions to the $[110]$ component add up to $+0.46 \times 10^{-6}$ and $-1.52 \times 10^{-6}$ $Å^{-3}$ $eV^{-1}$, respectively. The cancellation is stronger for the $z$ component, whose accumulated value reaches 1.75 times the total near $|\mathbf{k}| = 0.17$ before positive terms at larger wave vectors reduce it. This partial cancellation makes the magnitude sensitive to the mesh. Nevertheless, the negative lobe is common to all meshes.

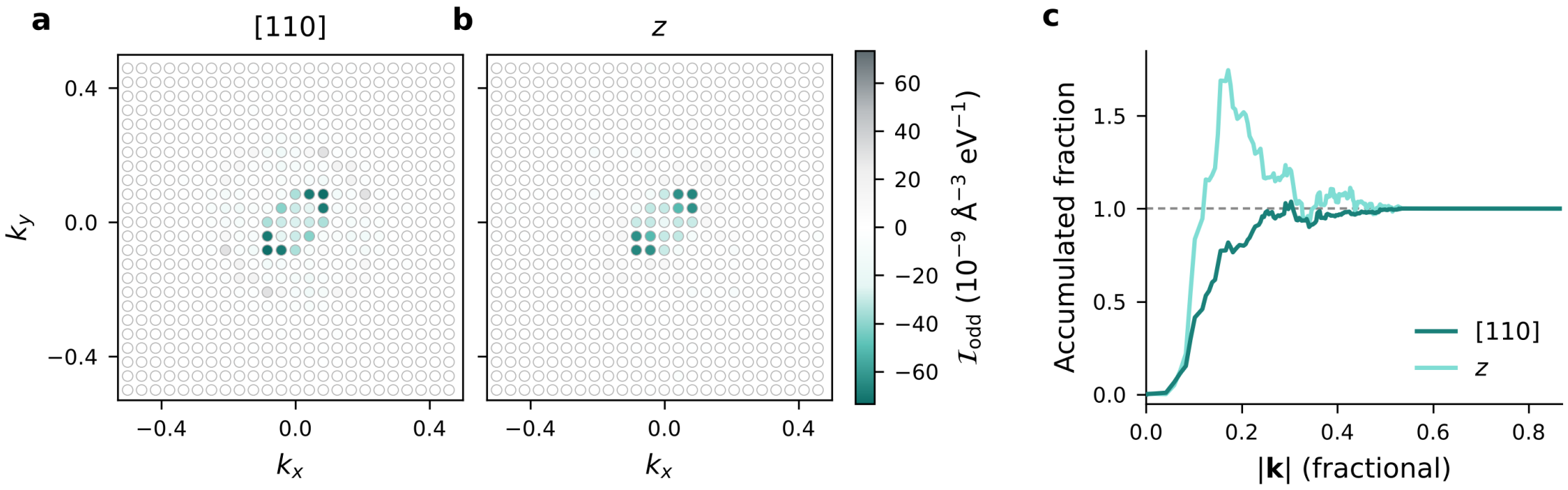

FIG. 3. Momentum-resolved response at 3.50 eV on the $24 \times 24 \times 24$ PAW mesh, with the amplitude and relaxation time of Fig. 2. (a) Contributions to the [110] component summed over $k_z$, in fractional coordinates. (b) Same for the $z$ component. (c) Signed contributions accumulated in order of increasing three-dimensional $|\mathbf{k}|$, normalized to the total of each component.

The interference term is proportional to the product of the two amplitudes, and the calculation on the $16 \times 16 \times 16$ PAW mesh confirms this dependence between 0.002 and 0.020 Å. For equal amplitudes and $\tau_0 = 10$ fs, increasing $A$ from 0.002 to 0.020 Å changes the response divided by $A^2$ by 1.05 % along $[110]$ and by 0.015 % along $z$. When each amplitude is varied separately around 0.020 Å at 10 fs, the logarithmic derivatives of the response magnitude differ by at most 3.3 % from unity, the value for a response proportional to $A_{10}A_{11}$ [18].

The same term predicts that the response varies as the sine of the relative phase. We tested this prediction at 3.50 eV on the $20 \times 20 \times 20$ PAW mesh. At 0.002 Å per pattern and $\tau_0 = 10$ fs, the response at $30°$, $45°$ and $60°$ deviates from $\mathcal{I}_{odd}(90°)\sin\phi$ by less than 0.008 % of the norm of the quadrature response, and by less than 0.02 % for $\tau_0 = 2$ fs [18]. Since $\mathbf{J}_{ph}$ carries the same factor, the weak-drive response is proportional to the phonon angular momentum. Reversing the sense of rotation inverts both the phonon magnetic moment and the predicted ballistic photocurrent. At 0.020 Å per pattern, a second harmonic in the phase appears. Its coefficient scales as $A^4$ to leading order, and for $\tau_0 = 10$ fs the deviations reach 0.7 % of the norm of the quadrature response [18]. For in-phase driving, the ionic trajectory is linear, the phonon angular momentum vanishes, and the handedness-odd response is zero by definition.

The magnitude of the effect is estimated by converting the response into a current density [18]. We take a probe polarized along $[1\bar{1}0]$ at 3.50 eV and a drive amplitude of 0.020 Å per pattern in quadrature. Within PBEsol and on the densest mesh, the handedness-odd photocurrent along $[110]$ amounts to 0.5–0.6 % of the equilibrium shift current along the same direction for $\tau_0 = 10$ fs, and to about 0.025 % for 2 fs. For the mode orientations shown in Fig. 1, this contribution reinforces the shift current for $g = +1$ and opposes it for $g = -1$. The equilibrium shift current, by contrast, is invariant under reversal of the handedness. Reversing the ionic rotation thus changes the current by 1.1–1.2 % of the equilibrium shift current at 10 fs.

These results suggest how the handedness-odd photocurrent could be detected. A polarization-shaped terahertz pulse could drive both modes, with its polarization adjusted to bring the ionic displacements into quadrature [16, 18]; a delayed optical pulse would probe the photocurrent. In rhombohedral $BaTiO_3$, a sharp Raman line at 173 $cm^{-1}$ (5.19 THz) [38] lies close to the calculated frequency of pattern 10 (5.20 THz). If both modes stay coherent after the pump, the delayed probe could sample the ionic rotation in the absence of the driving field. Comparing opposite ionic rotations at the same delay and matched amplitudes would then isolate the part of the signal odd under reversal. The amplitude of 0.020 Å is of the order of the displacements reached with intense terahertz fields. In $SrTiO_3$, for instance, a field of 880 kV/cm displaces the Ti ions by an estimated 1.3 pm at about 100 K [39].

The phonon-assisted ballistic current has a different origin. It arises from electron–phonon scattering summed over phonon modes and wave vectors, with the phonon population evaluated at 300 K [4]. In our case, instead, the current is controlled by the relative phase of two coherently driven zone-center modes, a parameter absent from the phonon-assisted mechanism.

With $G_0W_0$ quasiparticle energies, both components retain a common negative lobe on the three meshes, and a shift of 2.32 eV aligns the main spectral feature with PBEsol (End Matter). For either set of energies, this lobe lies between about 0.8 and 1.2 eV above the direct gap at Γ. In an experimental setup, it would be expected at a similar distance above the direct gap of the sample.

In conclusion, the sense of the ionic motion can control a photocurrent under linearly polarized light. The underlying mechanism resides in the interference between the absorption channels assisted by the two driven patterns, whose contribution to the transition rate is odd in momentum. The relative phase of the patterns acts as the control parameter. At weak drive the response changes as the sine of this phase, as does the phonon angular momentum, and it reverses with the handedness. For 0.020 Å per pattern and a relaxation time of 10 fs, the currents along $[110]$ for the two senses of rotation differ by 1.1–1.2 % of the equilibrium shift current. A pump–probe measurement that compares them at fixed probe polarization could isolate this contribution. The same mechanism could operate in other crystals without inversion symmetry in which two vibrational modes are coherently driven out of phase.

C.P.H., M.E.S., R.F., and F.I. acknowledge support from the Uruguayan institutions CSIC, ANII and PEDECIBA-Química.

During the preparation of this work, the authors used Claude (Anthropic) and ChatGPT (OpenAI) to assist with editing and revising the manuscript text. After using these tools, the authors reviewed and edited the content as needed and take full responsibility for the content of the publication.

Data used and produced in the development of this work will be made available from the corresponding author upon reasonable request.

## End Matter

Appendix A: Continuation of the Floquet states. The extended Floquet space contains replicas of each state. Fourteen Floquet states, one per band of the active space, enter Eqs. (6) and (7). We followed these states from zero to the target amplitude, at each wave vector and for each sense of rotation. The amplitude is increased in steps of $1.25 \times 10^{-4}$ Å, and the states of successive steps are matched by their overlap. The continuity of the valence and conduction subspaces is monitored at each step, and the step is halved where the smallest overlap falls below a threshold [18]. A change of Floquet representative shifts the quasienergy and relabels the corresponding harmonics of the source and velocity, which leaves the converged trace invariant [18]. The amplitude derivatives that give the normalized slopes were evaluated by central differences [18].

Appendix B: Quasiparticle energies. The corrections were computed with the $G_0W_0$ approximation in GPAW [40, 41]. They depend on band and wave vector [18]. At Γ, they increase the direct gap from 2.656 to 4.894 eV. The response was evaluated with the corrected energies on the $16 \times 16 \times 16$, $20 \times 20 \times 20$ and $24 \times 24 \times 24$ PAW meshes. A shift of 2.32 eV aligns each PBEsol spectrum with its quasiparticle counterpart (Fig. 4). Evaluated at 76 equally spaced energies from 5.20 to 5.95 eV, the Pearson correlations on the three meshes are 0.997, 0.971 and 0.990 for the $[110]$ component and 0.972, 0.994 and 0.982 for the $z$ component. Both components are negative on all three meshes at the sampled energies from 5.78 to 6.06 eV. To locate this interval relative to the excitonic absorption edge, we solved the Bethe–Salpeter equation for the equilibrium absorption [18]. After correcting for the wave-vector sampling, the first exciton with optical weight for the probe polarization lies at 4.64 eV, more than 1.1 eV below the lobe. The response is computed at the independent-particle level; the effect of electron–hole interactions on shift currents has been treated in Refs. [42–45].

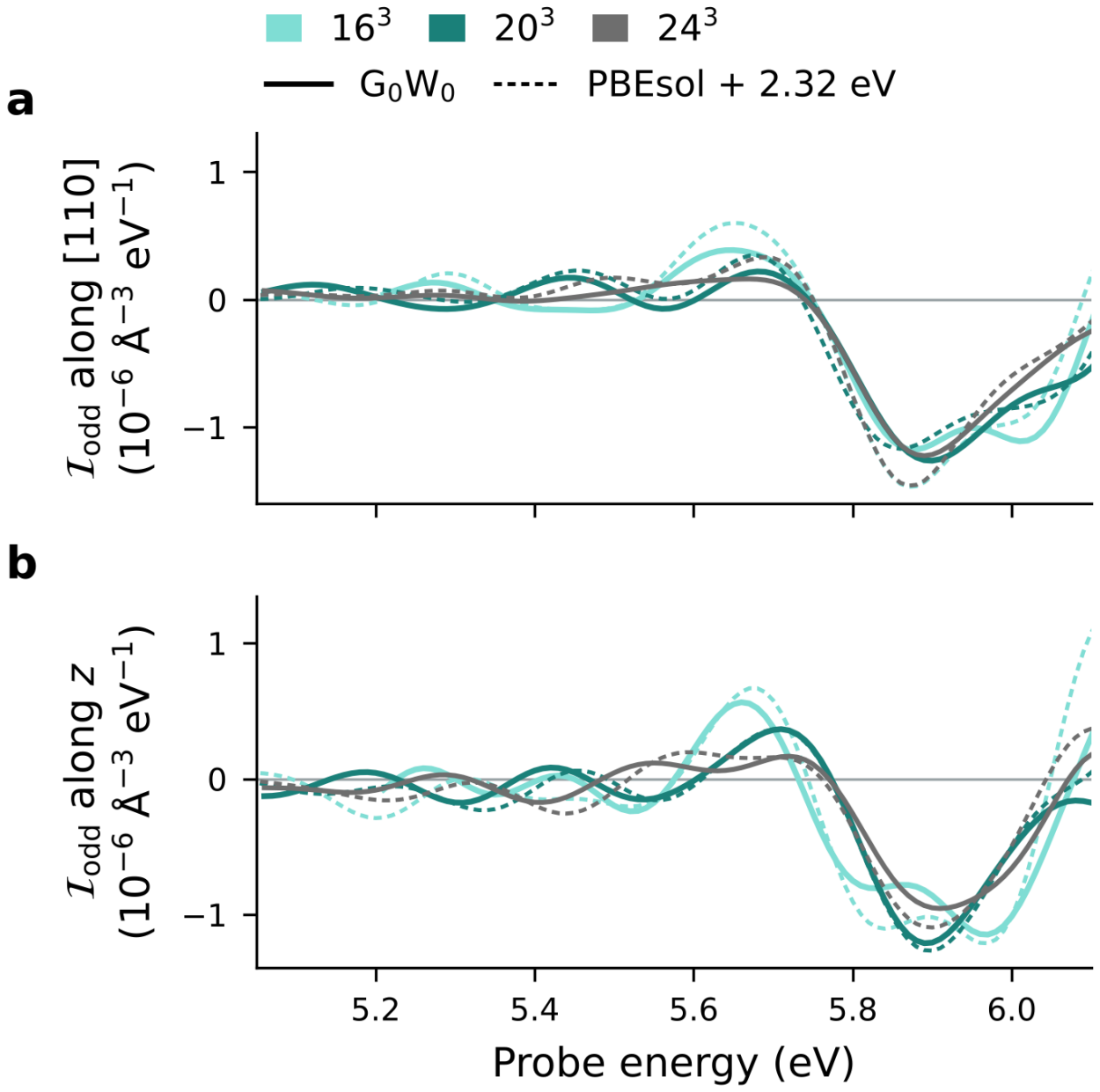

FIG. 4. Handedness-odd photoinjection response with $G_0W_0$ quasiparticle energies (solid lines) on the $16 \times 16 \times 16$, $20 \times 20 \times 20$ and $24 \times 24 \times 24$ PAW meshes, for an amplitude of 0.020 Å and a relaxation time of 10 fs. Dashed lines show the PBEsol spectrum of the same mesh displaced by 2.32 eV. (a) [110] and (b) $z$ components.

# Handedness-odd photoinjection from coherent phonon rotation in $BaTiO_3$

C. Pereyra Huelmo, Marc E. Segovia, Ricardo Faccio, and Federico Iribarne

Supplemental Material

Equations, figures and references of the Letter are cited as Eq. (1), Fig. 1 and so on. Those of this document carry the prefix S.

## S1. Computational details

Density functional theory calculations were performed with VASP [30, 31] using the PAW method [32, 33] and the PBEsol functional [34], without spin–orbit coupling and with a plane-wave cutoff of 550 eV. Relaxing the five-atom cell gives a nearly rhombohedral structure with polar axis $[11\bar{1}]$, which deviates from $R3m$ by less than $10^{-3}$ Å. The rhombohedral phase is the ground state of $BaTiO_3$ and is stable below 183 K [35]. For this phase, the PBEsol geometry gives a Raman spectrum in satisfactory agreement with experiment [36]. Of the 192 bands in the equilibrium calculation, bands 12–25 form the active space, nine of them occupied and five empty. Each displacement pattern is normalized so that its largest atomic displacement is unity per unit amplitude. Displacement patterns 10 and 11 each have a squared mass-weighted overlap greater than 99.98 % with a single Γ-point phonon mode, at 5.20375 and 5.12942 THz, respectively. Both patterns are driven at a common frequency of 5.16 THz with a fixed relative phase. For freely evolving modes with constant amplitudes, the frequency splitting of 0.0743 THz would shift the relative phase by 17.4° over an illustrative interval of 650 fs. From the sinusoidal phase dependence, this drift would reduce the weak-drive response by 4.6 % at the end of this interval and by 1.5 % on a uniform average over it.

The optical operator includes the PAW augmentation. This term accounts for 30.6 % of the norm of the equilibrium optical block for the transitions between the top two valence bands and the lowest conduction band. The augmentation interferes destructively with the plane-wave contribution at the wave vectors with the largest optical weight. The fundamental PBEsol gap is indirect, with the valence-band maximum at R and the conduction-band minimum at Γ, and amounts to 2.28 eV. The direct gap at Γ is 2.66 eV.

**Driving geometry.** The mode effective-charge vectors of patterns 10 and 11 were obtained from the Born effective charges, computed with PBEsol on an $8 \times 8 \times 8$ mesh. Per unit amplitude, their magnitudes are 5.20 $e$ and 6.88 $e$. The two vectors lie in the plane spanned by $[110]$ and $[001]$ and form an angle of 89.2°. A terahertz beam propagating along $[1\bar{1}0]$ can therefore drive both patterns through its transverse electric field. The probe polarization is then parallel to the propagation direction of the terahertz beam, so the two beams propagate along different directions. At the common drive frequency of 5.16 THz, the relative phase of the ionic displacements depends on the polarization of the internal terahertz field, the detunings and the mode linewidths. In the Floquet calculations, the ionic displacements are prescribed in quadrature.

## S2. Electron–phonon vertex in the PAW method

In the PAW method the eigenvalue problem is generalized, with an overlap operator $S$ that depends on the atomic positions. Equation (14) of Ref. [17] defines the vertex in the space of pseudo wave functions with the energy of the ket, their Eq. (15) fixes the convention for its adjoint, and their Eq. (26) relates it to the all-electron vertex. For $\mathbf{q} = 0$ and per unit displacement $Q$, in our notation,

$$D_{mn}^{PS,ket} = \langle \tilde{\psi}_m | \partial_Q \tilde{H} - \varepsilon_n \, \partial_Q S | \tilde{\psi}_n \rangle, \qquad \text{(S1)}$$

$$D_{mn}^{AE} - D_{mn}^{PS,ket} = (\varepsilon_n - \varepsilon_m) C_{mn}, \quad C_{mn} = \langle \tilde{\psi}_m | T^\dagger \, \partial_Q T | \tilde{\psi}_n \rangle, \quad S' = C + C^\dagger, \qquad \text{(S2)}$$

where $T$ is the PAW transformation and $C$ is the PAW connection in the basis of equilibrium bands. Our implementation exports two vertices. The first, $D^{AE}$, follows the all-electron convention. The second, $D^{PS,bra}$, follows the pseudo convention with the energy of the bra, which differs from Eq. (S1) by $(\varepsilon_n - \varepsilon_m){S'}_{mn}$, so that

$$(D^{AE} - D^{PS,bra})_{mn} = (\varepsilon_n - \varepsilon_m)(C - S')_{mn} = -(\varepsilon_n - \varepsilon_m)(C^\dagger)_{mn}. \qquad \text{(S3)}$$

We verified this identity numerically (Table S1). We use the Hermitized all-electron vertex in Eq. (3). In a sum over states, the term $(\varepsilon_n - \varepsilon_m)C_{mn}$ leaves, after division by the energy difference, a contribution $C_{rn}$ with no energy denominator for every remote band $r$. The energy denominator cancels algebraically, so this contribution lacks the usual inverse-energy suppression at large energies of the remote state and must be cancelled. The electron–phonon vertices reproduce the finite-difference derivatives of the band energies to within 0.5 %.

## S3. Phonon-induced optical vertex

The perturbative vertex of Eq. (4) is

$${O'}_{\nu} = \mathrm{Herm}\left[ {O'}_{\nu,expl} + X_\nu + X_\nu^\dagger - Y_\nu - Y_\nu^\dagger \right], \qquad \text{(S4)}$$

$$(X_\nu)_{ab} = \sum_{r \in remote} \frac{(D_\nu)_{ar} (O_0)_{rb}}{\varepsilon_a - \varepsilon_r}, \quad (Y_\nu)_{ab} = \sum_{j \in \mathcal{A} \cup \mathcal{R}} (O_0)_{aj} \, (C_\nu)_{jb}, \qquad \text{(S5)}$$

with $a, b$ in the active space. The sum over $j$ includes all active bands, $\mathcal{A}$, and the remote bands retained in $X_\nu$, $\mathcal{R}$, with the cutoff measured from the energy of band 21 at each $\mathbf{k}$. The mixing term $X_\nu$ has the structure of Eqs. (2) and (3) of Ref. [19]. The term $O'_{\nu,expl}$ is the derivative of the optical operator evaluated with displaced projectors and fixed equilibrium wave functions. Only the augmentation contributes to it. The remote part of $Y_\nu$ and its adjoint cancel the denominator-free terms generated by Eq. (S2) in $X_\nu$ and its adjoint. The active part accounts for the motion of the PAW basis within the retained subspace. Mixing among active bands is generated by the Floquet Hamiltonian, so $O'_\nu$ omits it to avoid counting it twice.

The sum over remote bands converges slowly with the energy cutoff of the remote states. Production calculations use a cutoff of 94 eV above band 21 at each wave vector. At a fixed cutoff of 66 eV, increasing the number of bands from 128 to 192 changes $\partial_Q M$ by less than 0.001 % in relative Frobenius norm for both patterns, so the convergence is set by which states enter the sum. The resulting accuracy of the vertex is quantified after Eq. (S8). The effect of the cutoff on the response was tested on the $10 \times 10 \times 10$ mesh with 208 bands, with the cutoff applied to the derivatives of both the optical operator and the velocity. Raising the cutoff from 94 to 98 eV changes the handedness-odd response at 3.50 eV and 0.020 Å by less than 1.6 % and preserves the sign of both components (Table S1). The 100 pairs of wave vectors with the largest contributions keep their sign. The pairs that change sign carry less than 0.008 % of the sum of the absolute contributions.

The choice of active space was tested by reducing it from fourteen to twelve bands, bands 12–23, which keep the nine valence bands and the three lowest conduction bands. Bands 24 and 25 then enter the remote-state sums of the optical and velocity derivatives. On the $10 \times 10 \times 10$ and $16 \times 16 \times 16$ meshes at 0.020 Å and 3.50 eV, the response changes by at most 1.5 % and both components keep their sign (Table S1). In the cutoff and active-space tests, the Floquet truncation was checked at the wave vectors where the continuation required a bisection or the minimum squared singular value of a subspace overlap matrix fell below 0.999, together with those most sensitive to the cutoff or to the active space and their symmetry partners. This selection gave 45 points for twelve bands and 42 for fourteen. Evaluating them with 23 and 27 Floquet replicas reproduces the changes above to the reported precision, as does raising the truncation order from 11 to 13 on the $16 \times 16 \times 16$ mesh. The division of the response between the term with the equilibrium velocity and the velocity correction depends on the active space. For the $z$ component at $\tau_0 = 2$ fs on the $16 \times 16 \times 16$ mesh, the two terms change by $+7.42$ and $-7.38$ percentage points and nearly compensate each other. Mixing within the active space enters through the Floquet Hamiltonian, whereas mixing with the remote states enters through the derivatives.

For the finite-difference route we compute the optical operator in displaced geometries, $O_\nu(\pm Q)$ with $Q = 0.010$ Å, and transport it to the equilibrium basis with the overlap between equilibrium and displaced states, corrected to first order with the connection:

$$K(\pm Q) = (1 \pm Q\, C_\nu) K^0(\pm Q), \quad K^0_{mn}(\pm Q) = \langle \tilde{\psi}_m(0) | S(0) | \tilde{\psi}_n(\pm Q) \rangle, \qquad \text{(S6)}$$

$$U_\pm = K(\pm Q)[K(\pm Q)^\dagger K(\pm Q)]^{-1/2}, \quad O'_{\nu,align} \simeq \frac{U_+ O_\nu(+Q) U_+^\dagger - U_- O_\nu(-Q) U_-^\dagger}{2Q}. \qquad \text{(S7)}$$

The unitary factor of the overlap is the standard multiband parallel transport (Sec. 3.6.2 and Appendix B of Ref. [20]). The correction in Eq. (S6) accounts for the fact that the PAW transformation moves with the atoms.

As a phase-independent reference we use the polarization tensor of the transition block from the top two valence bands, 19 and 20, to the lowest conduction band, 21,

$$M_{\alpha\beta}(\mathbf{k}) = \sum_{n \in \{19,20\}} \left(p^\alpha_{n,21}\right)^* p^\beta_{n,21}, \quad \partial_Q M_{\alpha\beta} \simeq \frac{M_{\alpha\beta}(+Q) - M_{\alpha\beta}(-Q)}{2Q}, \qquad \text{(S8)}$$

which is invariant under band phases and under rotations within the pair. Its derivative from self-consistent displaced calculations is compared with the prediction of each vertex, after adding the mixing within the active space computed from $D_\nu$. At the axial wave vectors, the aligned vertex reproduces this derivative with errors of 0.08–0.21 %. For the perturbative vertex of Eq. (S4) at the production cutoff of 94 eV, the relative Frobenius errors in $\partial_Q M$ are 1.49 % and 3.64 % for patterns 10 and 11, respectively, down from 5.86 % and 11.81 % at 66 eV. Both comparisons use 192 bands and the same 16 wave vectors, with central differences at ±0.010 Å as the reference. The optical tensor summed over the transitions from bands 18–20 to bands 21–23 changes by 0.25 % between central differences taken with displacements of 0.010 and 0.020 Å at the 18 wave vectors tested.

## S4. Floquet Hamiltonian, velocities and truncation

With replicas ordered from $-N$ to $+N$ and time basis $e^{in\Omega t}$, the sideband $s$ of the Letter, defined by the factor $e^{-is\Omega t}$, corresponds to $n = -s$. The blocks of the Floquet Hamiltonian are

$$(H_F)_{nn} = H_0 + n\hbar\Omega\, I, \quad (H_F)_{n+1,n} = \frac{A}{2}(D_{10} - i\, g\, D_{11}), \quad (H_F)_{n,n+1} = \frac{A}{2}(D_{10} + i\, g\, D_{11}), \qquad \text{(S9)}$$

and the optical operator has the same structure, with $O_0$ on the diagonal and $\frac{A}{2}(O'_{10} \mp i\,g\,O'_{11})$ in the blocks $(n \pm 1, n)$. At zero amplitude, the selected states belong to the central replica. We then track them by overlap with the states at the preceding amplitude, using the adaptive continuation described in Sec. S6. The cycle-averaged velocity of a Floquet state $\alpha$ with replica coefficients $u_{\alpha n}$ is

$$
\begin{aligned}
\bar{\mathbf{v}}_{\alpha}(\mathbf{k}, g) = \sum_{n} u_{\alpha n}^{\dagger}\, \mathbf{v}_0(\mathbf{k})\, u_{\alpha n} + 2\,\mathrm{Re} \sum_{n} u_{\alpha,n+1}^{\dagger}\, \mathbf{V}_{+}(\mathbf{k})\, u_{\alpha n}, \quad \mathbf{V}_{+} & \\
= \frac{A}{2}(\mathbf{v}'_{10} - i\,g\,\mathbf{v}'_{11}), & \qquad \text{(S10)}
\end{aligned}
$$

where $\mathbf{v}_0$ is the equilibrium velocity matrix in the active space. Equation (S10) gives the diagonal average, and Eq. (7) also uses the off-diagonal elements and the nonzero harmonics of the velocity. The velocity operator also includes its linear dependence on the displacements. Its derivatives $\mathbf{v}'_{\nu}$ are constructed as the optical vertex of Eq. (S4) for the directions of the current, and they enter the harmonics of the velocity with the structure of Eq. (S9). At 3.50 eV, 0.020 Å and $\tau_0 = 10$ fs on the $16 \times 16 \times 16$ mesh, this term increases the magnitude of the response by 0.38 % along $[110]$ and by 1.00 % along $z$. For $\tau_0 = 2$ fs it increases the magnitude by 2.56 % along $[110]$ and decreases it by 5.80 % along $z$.

The sources of Eq. (6) are built from the matrix of optical amplitudes $\mathcal{A}(t)$ from the valence to the conduction manifold. Each amplitude carries the square root of a normalized Gaussian of width $\sigma$ centered at the transition energy. The time average of the diagonal elements of the source then reproduces the golden-rule rate, and the off-diagonal elements carry the coherence of the source.

The calculations retain nineteen replicas, with orders from −9 to +9. The truncation was tested at the wave vectors flagged by the tracking of the Floquet states, where a step of the continuation had to be refined. At these wave vectors the response was also evaluated with 23 replicas, and the 23-replica values were used wherever they differed. A calculation with 27 replicas reproduces them. Table S1 gives the number of flagged pairs and the size of the changes on each mesh. On the $16 \times 16 \times 16$ mesh, with the changed pairs replaced, the response at 3.50 eV agrees with a calculation with fifteen replicas to within 0.04 % for $\tau_0 = 10$ fs. On the $24 \times 24 \times 24$ mesh, the change of each pair $(\mathbf{k}, -\mathbf{k})$ was taken as the largest absolute change of its weighted contribution over 401 probe energies from 2 to 6 eV, both current components and both relaxation times. The largest change of the spectra between 23 and 27 replicas occurs at 5.03 eV. At 0.002 Å, the 11 flagged pairs give the same values with 19 and 23 replicas.

The mirror symmetry provides an independent test of the truncation. The component of the handedness-odd response along $[1\bar{1}0]$, the normal to the mirror, is zero by symmetry. On the $16 \times 16 \times 16$ mesh at 3.50 eV, the truncation at 19 replicas leaves a component of 73 % and 1.8 % of the $[110]$ component for $\tau_0 = 2$ and 10 fs, concentrated in one set of four wave vectors related by symmetry. Evaluating the flagged wave vectors with 23 replicas removes it (Table S1), and 27 replicas leave the values unchanged. No symmetry averaging was applied.

## S5. Time reversal with relaxation

For each term of the trace in Eq. (7), let $Z = v_{ba}^{(-\ell)} G_{ab}^{(\ell)}$ and let $W$ be the weight of Eq. (6). Under $(\mathbf{k}, g) \rightarrow (-\mathbf{k}, -g)$, $Z \rightarrow -Z^*$, while $W$ is evaluated with the same quasienergy difference. The real parts are

$$
\begin{aligned}
\mathrm{Re}(WZ) = \mathrm{Re}\,W\,\mathrm{Re}\,Z - \mathrm{Im}\,W\,\mathrm{Im}\,Z, \quad \mathrm{Re}(-WZ^*) & \\
= -\mathrm{Re}\,W\,\mathrm{Re}\,Z - \mathrm{Im}\,W\,\mathrm{Im}\,Z. & \qquad \text{(S11)}
\end{aligned}
$$

Denoting by $J'$ and $J''$ the sums of the terms that carry $\mathrm{Re}\,W$ and $\mathrm{Im}\,W$, the current obeys $J(\mathbf{k}, g) = J' + J''$ and $J(-\mathbf{k}, -g) = -J' + J''$. For the handedness-odd part, $j_{odd}(\mathbf{k}) = [J(\mathbf{k}, +1) - J(\mathbf{k}, -1)]/2$, it follows that

$$
J'_{odd}(-\mathbf{k}) = J'_{odd}(\mathbf{k}), \quad J''_{odd}(-\mathbf{k}) = -J''_{odd}(\mathbf{k}). \qquad \text{(S12)}
$$

The contribution of $J''$ cancels in the sum over a pair, which leaves the weight of Eq. (8). These relations hold between Floquet bases paired by time reversal. With another choice of phases or replicas, the comparison is made after the corresponding transformation or on the trace. At the PAW nodes tested on the $12 \times 12 \times 12$ and $16 \times 16 \times 16$ meshes, the relations for $J'$ and $J''$ hold with residuals of about $10^{-11}$ and $10^{-12}$ for values between $10^{-8}$ and $10^{-6}$, and shifting the replica that represents a Floquet state changes the result by less than $10^{-16}$. On the $16 \times 16 \times 16$ mesh at 0.020 Å, the contribution of $\mathrm{Im}\,W$ to the handedness-odd integral is of order $10^{-16}$ $Å^{-3}$ $eV^{-1}$, against $1.06 \times 10^{-6}$ $Å^{-3}$ $eV^{-1}$ for $\mathrm{Re}\,W$.

The coherences between Floquet states are retained in Eq. (6). For $\tau_0 = 10$ fs, $\hbar/\tau_0 = 65.8$ meV is larger than separations between bands of the active space, such as the 42.7 meV between bands 19 and 20 at $\mathbf{k} = (13,3,13)/16$.

## S6. Numerical checks

Table S1 lists the numerical checks. All meshes use a remote-band cutoff of 94 eV measured from the energy of band 21 at each $\mathbf{k}$. The values of $\mathcal{I}_{odd}$ are Brillouin-zone averages obtained from Eqs. (6)–(8) after dividing by $\tau_0$, before conversion to current density.

TABLE S1. Numerical checks.

| Check | Result |
| --- | --- |
| Identity between vertices, Eq. (S3) | Maximum relative residual $3 \times 10^{-15}$ |
| Equilibrium overlap | $\langle \tilde{\psi}_m \vert S(0) \vert \tilde{\psi}_n \rangle$ reproduces $\delta_{mn}$ to $7.8 \times 10^{-11}$ |
| Scale and pattern of the modes | Energy derivatives against finite differences: error below 0.5 % |
| Aligned vertex against Eq. (S8) | Error of 0.08–0.21 % at the axial wave vectors |
| Perturbative optical vertex against Eq. (S8), cutoff of 94 eV | Relative Frobenius error of 1.49 % and 3.64 % for patterns 10 and 11, with 192 bands at 16 wave vectors |
| Floquet truncation at 0.020 Å, $16 \times 16 \times 16$ mesh | Of the 77 flagged pairs, three change between 19 and 23 replicas and the others change by less than $2 \times 10^{-11}$ Å$^{-3}$ eV$^{-1}$; with 27 replicas the values of the three are reproduced to within $5 \times 10^{-13}$ Å$^{-3}$ eV$^{-1}$ |
| Floquet truncation at 0.020 Å, $20 \times 20 \times 20$ mesh | Of the 115 flagged pairs, one changes between 19 and 23 replicas, and 27 replicas reproduce its value to within $3 \times 10^{-14}$ Å$^{-3}$ eV$^{-1}$; the response at 3.50 eV changes by less than 0.012 % at 2 fs and 0.002 % at 10 fs |
| Floquet truncation at 0.020 Å, $24 \times 24 \times 24$ mesh | Of the 164 flagged pairs, 20 change by more than $2 \times 10^{-11}$ Å$^{-3}$ eV$^{-1}$ between 19 and 23 replicas and 10 by more than $5 \times 10^{-13}$ Å$^{-3}$ eV$^{-1}$ between 23 and 27; with 27 replicas the response at 3.50 eV changes by less than $3 \times 10^{-4}$ % and the spectra by at most 0.59 % of their peak magnitude |
| Floquet truncation with quasiparticle energies | The 76 and 134 flagged pairs of the $16 \times 16 \times 16$ and $20 \times 20 \times 20$ meshes change by less than $4 \times 10^{-10}$ Å$^{-3}$ eV$^{-1}$ between 19 and 23 replicas |
| Time reversal, $16 \times 16 \times 16$ mesh, 3.50 eV, 0.020 Å | Contributions at $\mathbf{k}$ and $-\mathbf{k}$ agree to within about $5 \times 10^{-9}$ of the largest single-$\mathbf{k}$ contribution |

| Check | Result |
| --- | --- |
| Mirror that exchanges $x$ and $y$, same calculation | Contributions at mirror-related wave vectors agree to $10^{-11}$ |
| Mirror normal to $[1\bar{1}0]$, 3.50 eV, 0.020 Å, $16 \times 16 \times 16$ mesh | The component along the normal is zero by symmetry; the computed component is 0.023 % and 0.004 % of the $[110]$ component for $\tau_0 = 2$ and 10 fs, with no symmetry averaging |
| Remote-band cutoff, $10 \times 10 \times 10$ mesh, 208 bands | Raising the cutoff from 94 to 98 eV changes the response by 1.13 % and 1.54 % along $[110]$ and by 0.18 % and 0.36 % along $z$, for $\tau_0$ = 2 and 10 fs, with no change of sign |
| Active space reduced from 14 to 12 bands, $10 \times 10 \times 10$ and $16 \times 16 \times 16$ meshes | The response changes by at most 1.47 % along $[110]$ and 0.67 % along $z$ on the $10 \times 10 \times 10$ mesh, and by at most 1.50 % and 0.13 % on the $16 \times 16 \times 16$ mesh; both components keep their sign |
| Amplitude scaling, $16 \times 16 \times 16$ mesh, 3.50 eV | Between 0.002 and 0.020 Å, $\mathcal{I}_{odd}/A^2$ changes by 1.05 % along $[110]$ and 0.015 % along $z$ for $\tau_0 = 10$ fs, and by 3.71 % and 1.85 % for $\tau_0 = 2$ fs |

**Continuation of the Floquet states.** The states of successive amplitude steps are matched by maximizing the sum of their squared overlaps with the Hungarian algorithm. To allow for rotations among nearly degenerate states, the continuity is monitored separately in the valence and conduction subspaces through the smallest singular value of the corresponding overlap matrices. When its square falls below 0.995 in either subspace, the amplitude interval is bisected recursively until the criterion is met. The initial step of $1.25 \times 10^{-4}$ Å gives 16 steps up to 0.002 Å and 160 steps up to 0.020 Å.

**Momentum-resolved response.** On the $24 \times 24 \times 24$ mesh of Fig. 3, the ten largest pair contributions account for 7.4 % of the sum of absolute pair contributions along $[110]$ and 8.0 % along $z$. Reaching 50 % requires 200 and 185 pairs, respectively.

**Band-resolved optical weight.** To identify the electronic transitions sampled by the probe, we evaluated the equilibrium optical weight of each transition from a valence band $v$ to a conduction band $c$,

$$w_{vc}(\mathbf{k}) = \left|\langle c\mathbf{k}|O_{0,\mathbf{k}}|v\mathbf{k}\rangle\right|^2 \frac{1}{\sqrt{2\pi}\,\sigma} \exp\left[-\frac{(\varepsilon_{c\mathbf{k}} - \varepsilon_{v\mathbf{k}} - \hbar\omega)^2}{2\sigma^2}\right], \qquad \text{(S13)}$$

where $O_{0,\mathbf{k}}$ is the equilibrium optical operator of Eq. (4) for the probe polarization along $[1\bar{1}0]$. The energies are those of PBEsol, with $\hbar\omega = 3.50$ eV and the Gaussian broadening of the photocurrent calculation, $\sigma = 0.08$ eV. This weight is defined at zero phonon amplitude and is independent of $\tau_0$. The share of each transition is

$$f_{vc} = \frac{\sum_{\mathbf{k}\in\mathcal{S}} w_{vc}(\mathbf{k})}{\sum_{v'=12}^{20}\sum_{c'=21}^{25}\sum_{\mathbf{k}\in\mathcal{S}} w_{v'c'}(\mathbf{k})}, \qquad \text{(S14)}$$

where $\mathcal{S}$ is the region $|\mathbf{k}| \leq 0.30$ in fractional coordinates. On the $24 \times 24 \times 24$ PAW mesh, $\mathcal{S}$ contains 1551 of the 13,824 wave vectors. Transitions from bands 17–20 to bands 21–23 account for 99.51 % of the equilibrium optical weight in $\mathcal{S}$. The transition across the gap, $20 \rightarrow 21$, carries 0.83 %. The $20 \rightarrow 23$ transition has an energy of 2.80 eV at Γ, comes into resonance away from Γ and carries 14.6 %. The $17 \rightarrow 23$ transition is nearly resonant at Γ (3.503 eV), where its small optical matrix element limits its share of the weight at that wave vector to 0.009 %. Its share increases to 3.67 % upon integration over $\mathcal{S}$. The photocurrent additionally depends on carrier velocities and coherences, which allow contributions from different transitions to cancel.

## S7. Amplitude and phase dependence

The Letter states that the weak-drive response is proportional to the product of the two pattern amplitudes and to the sine of their relative phase. This section reports the calculations behind both statements and the leading corrections at 0.020 Å.

**Amplitude derivatives.** The derivatives that enter the normalized slopes were evaluated on the $16 \times 16 \times 16$ PAW mesh at 3.50 eV, with the relative phase fixed at quadrature. One amplitude was set to 0.01975 or 0.02025 Å while the other was kept at 0.020 Å. The same factor, 0.9875 or 1.0125, was applied to the selected pattern in the first harmonics of $H$, $O$ and $v$ in Eqs. (S9) and (S10). The equilibrium operators and the derivatives per unit displacement were held fixed, and the slopes were evaluated by central differences. The truncation test of Sec. S4 was applied to the union of the pairs flagged in the four displaced calculations. For $\tau_0 = 10$ fs, the slopes are 0.967 and 0.971 for pattern 10 along $[110]$ and $z$, and 1.006 and 1.020 for pattern 11. For $\tau_0 = 2$ fs they are 0.954 and 0.974 for pattern 10, and 0.970 and 0.988 for pattern 11. The response at the central amplitude differs from the mean of the two displaced values by less than 0.002 % in all eight cases.

**Higher-order terms in the amplitude scaling.** To identify the contributions beyond second order, $\mathcal{J}_{odd}/A^2$ was described by the expansion $c\,(1 + b_4A^2 + b_6A^4)$ for both components and relaxation times. The coefficients were fixed by the values at 0.002 and 0.020 Å and by the sum of the two normalized slopes at 0.020 Å, on the $16 \times 16 \times 16$ PAW mesh at 3.50 eV. The expansion then predicts the response at 0.010 and 0.015 Å, which was calculated independently. The eight calculated values agree with the predictions to within 0.007 %. Including the sixth-order term reduces the largest prediction error from 0.12 %, for the $z$ component at $\tau_0 = 10$ fs, to below 0.007 %. Between 0.002 and 0.020 Å, the fourth- and sixth-order terms change $\mathcal{I}_{odd}/A^2$ by $-0.771$ % and $-0.280$ % along $[110]$, and by $+0.443$ % and $-0.458$ % along $z$, for $\tau_0 = 10$ fs. For $\tau_0 = 2$ fs the fourth-order term dominates, with $-3.82$ % along $[110]$ and $-1.84$ % along $z$. The weak amplitude dependence of the $z$ component at 10 fs is therefore consistent with a near cancellation between the fourth- and sixth-order contributions.

**Phase dependence.** On the $20 \times 20 \times 20$ PAW mesh at 0.020 Å, the response was computed at seven relative phases between 30° and 150°. Two harmonics, $\mathcal{I}_{odd}(\phi) = C_1 \sin\phi + C_2 \sin 2\phi$, reproduce the seven values with a relative RMS error below 0.05 % for both components and relaxation times (Fig. S1). The coefficient of the second harmonic was also obtained from complementary phases as $B(\phi) = [\mathcal{I}_{odd}(\phi) - \mathcal{I}_{odd}(180^\circ - \phi)]/(2\sin 2\phi)$. For the pairs 30°–150°, 45°–135° and 60°–120°, its values agree with their mean to within 0.08 %. At 0.002 Å, the response at 30°, 45° and 60° deviates from $\mathcal{I}_{odd}(90^\circ)\sin\phi$ by 0.0061 %, 0.0071 % and 0.0061 % of the norm of the quadrature response for $\tau_0 = 10$ fs, and by 0.0170 %, 0.0196 % and 0.0170 % for $\tau_0 = 2$ fs. At 0.020 Å and $\tau_0 = 10$ fs, the deviations at the same phases are 0.6 %, 0.7 % and 0.6 %. The $[110]$ component follows $\mathcal{I}_{odd}(90^\circ)\sin\phi$ to within 0.4 % of its quadrature value at both relaxation times. For $\tau_0 = 2$ fs, the $z$ component shows a larger relative departure on this mesh, and its magnitude is particularly sensitive to the wave-vector mesh (Sec. S8).

**Amplitude dependence of the angular correction.** The coefficient $B$ of $\sin 2\phi$ probes a distinct higher-order effect, which vanishes in quadrature. We evaluated $B$ at amplitudes of 0.010, 0.015 and 0.020 Å for relaxation times of 2 and 10 fs. The results are consistent with the expansion $B(A) = d_4 A^4 + d_6 A^6 + \mathcal{O}(A^8)$. With $d_4$ and $d_6$ determined from the two endpoint amplitudes, the expansion reproduces the independently calculated values at 0.015 Å to within 0.2 % for both components and relaxation times [Fig. S1(c)]. At 0.015 Å, raising the Floquet truncation order from 15 to 17 (31 to 35 replicas) changes the integrated angular coefficient by less than $5 \times 10^{-6}$ %.

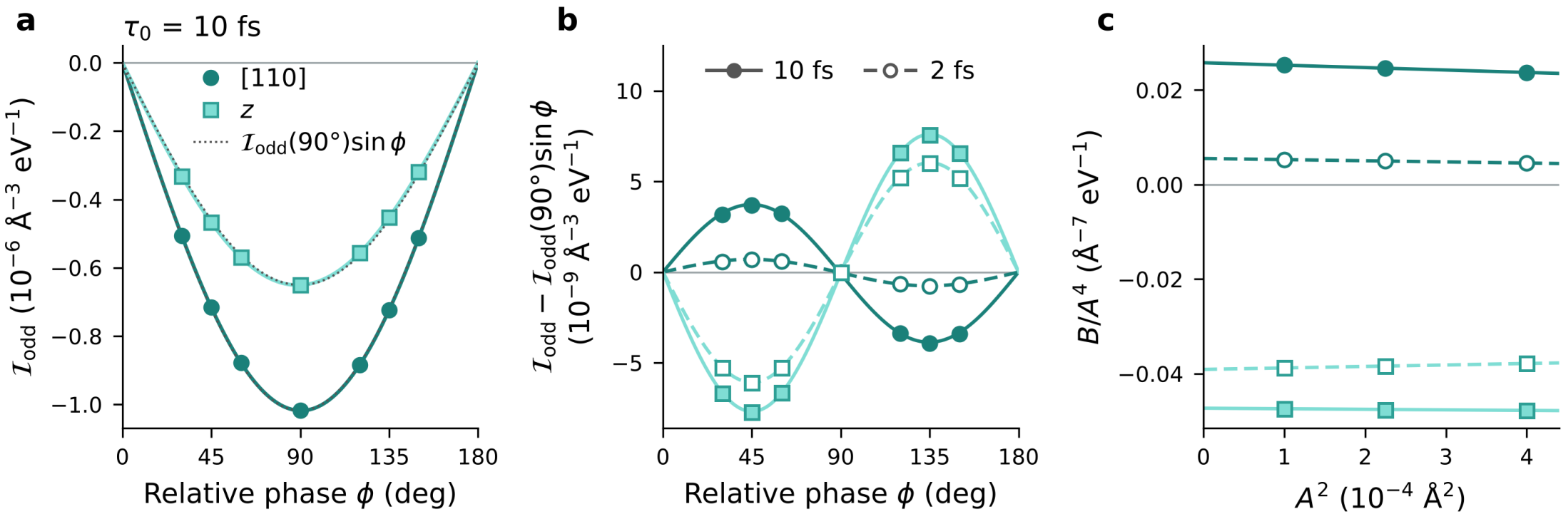

FIG. S1. Phase dependence of the handedness-odd response at 3.50 eV and 0.020 Å per pattern on the $20 \times 20 \times 20$ PAW mesh. (a) Response as a function of the relative phase for $\tau_0 = 10$ fs. Symbols are the calculated values, solid lines the two-harmonic form $C_1 \sin\phi + C_2 \sin 2\phi$, and dotted lines $\mathcal{I}_{odd}(90°)\sin\phi$. (b) Difference between the response and $\mathcal{I}_{odd}(90°)\sin\phi$ for $\tau_0 = 10$ fs (filled symbols, solid lines) and 2 fs (open symbols, dashed lines). (c) Coefficient $B$ of $\sin 2\phi$, obtained from the 45°–135° pair and divided by $A^4$, as a function of $A^2$. Each line is fixed by the values at 0.010 and 0.020 Å.

## S8. Convergence with the wave-vector mesh

At 0.020 Å and $\tau_0 = 10$ fs, the response at 3.50 eV on the $16 \times 16 \times 16$, $20 \times 20 \times 20$ and $24 \times 24 \times 24$ PAW meshes is $-1.06 \times 10^{-6}$, $-1.02 \times 10^{-6}$ and $-1.06 \times 10^{-6}$ Å$^{-3}$ eV$^{-1}$ along $[110]$, and $-1.06 \times 10^{-6}$, $-0.65 \times 10^{-6}$ and $-0.59 \times 10^{-6}$ Å$^{-3}$ eV$^{-1}$ along $z$. The minimum of the $z$ component is $-1.21 \times 10^{-6}$ Å$^{-3}$ eV$^{-1}$ at 3.65 eV on the $16 \times 16 \times 16$ mesh and $-1.27 \times 10^{-6}$ Å$^{-3}$ eV$^{-1}$ at 3.58 eV on the $20 \times 20 \times 20$ mesh.

Denser meshes are accessible with Wannier-interpolated operators [37]. We constructed the 40-band Wannier Hamiltonian on a $16 \times 16 \times 16$ PAW mesh from the Kohn–Sham eigenvalues and the Wannier gauge matrices. The PAW matrix elements of the optical operator, the two electron–phonon vertices, the optical derivatives and the velocity operator were embedded from the 14-band active space into the same 40-dimensional gauge. We interpolated the Hamiltonian and the embedded operator matrices on the target mesh, and diagonalized the interpolated Hamiltonian at each wave vector.

On the dense meshes, the energies are taken from non-self-consistent PAW calculations on the same mesh and only the operators are interpolated. These production calculations use the 12-band active space, bands 12–23, with bands 24 and 25 included as remote bands. For this construction, the active-band energies agree with the reference energies to within 0.058 meV after aligning the energy zero. On the $20 \times 20 \times 20$ mesh, this route reproduces the direct PAW response with the same active space to within 0.7 % along $[110]$ and 4.7 % along $z$ for $\tau_0 = 2$ fs, and to within 0.6 % for $\tau_0 = 10$ fs. On the $24 \times 24 \times 24$ mesh, the reduction of the active space and the interpolation were assessed separately at 3.50 eV. Reducing the active space from fourteen to twelve bands in the direct PAW calculation changes the response by $-0.14$ % along $[110]$ and $-0.29$ % along $z$ for $\tau_0 = 10$ fs, and by $-0.96$ % and $+2.95$ % for $\tau_0 = 2$ fs. With twelve bands, the interpolated operators change the direct PAW response by $-0.41$ % and $+0.69$ % for $\tau_0 = 10$ fs, and by $-0.43$ % and $+1.33$ % for $\tau_0 = 2$ fs. Both approximations preserve the sign of each component at both relaxation times. Table S2 lists the response at 3.50 eV and 0.020 Å on the $20 \times 20 \times 20$, $40 \times 40 \times 40$, $60 \times 60 \times 60$ and $60 \times 60 \times 120$ meshes. Figure S2 shows the same values relative to the $60 \times 60 \times 120$ mesh, together with the displaced mesh described below.

TABLE S2. Handedness-odd response at 3.50 eV and 0.020 Å on interpolated meshes, in units of $10^{-6}$ $Å^{-3}$ $eV^{-1}$. The dispersion columns give the relative standard deviation among the eight shifted $30 \times 30 \times 30$ meshes that compose the $60 \times 60 \times 60$ mesh and among the eight shifted $30 \times 30 \times 60$ meshes that compose the $60 \times 60 \times 120$ mesh.

| $\tau_0$ | Component | $20^3$ | $40^3$ | $60^3$ | Dispersion, $30^3$ | $60^2 \times 120$ | Dispersion, $30^2 \times 60$ |
| --- | --- | --- | --- | --- | --- | --- | --- |
| 2 fs | $[110]$ | −0.295 | −0.207 | −0.213 | 10.8 % | −0.213 | 10.7 % |
| 2 fs | $z$ | −0.063 | −0.138 | −0.123 | 37.4 % | −0.123 | 4.0 % |
| 10 fs | $[110]$ | −1.011 | −0.936 | −0.947 | 2.5 % | −0.947 | 2.1 % |
| 10 fs | $z$ | −0.649 | −0.788 | −0.776 | 5.7 % | −0.775 | 0.5 % |

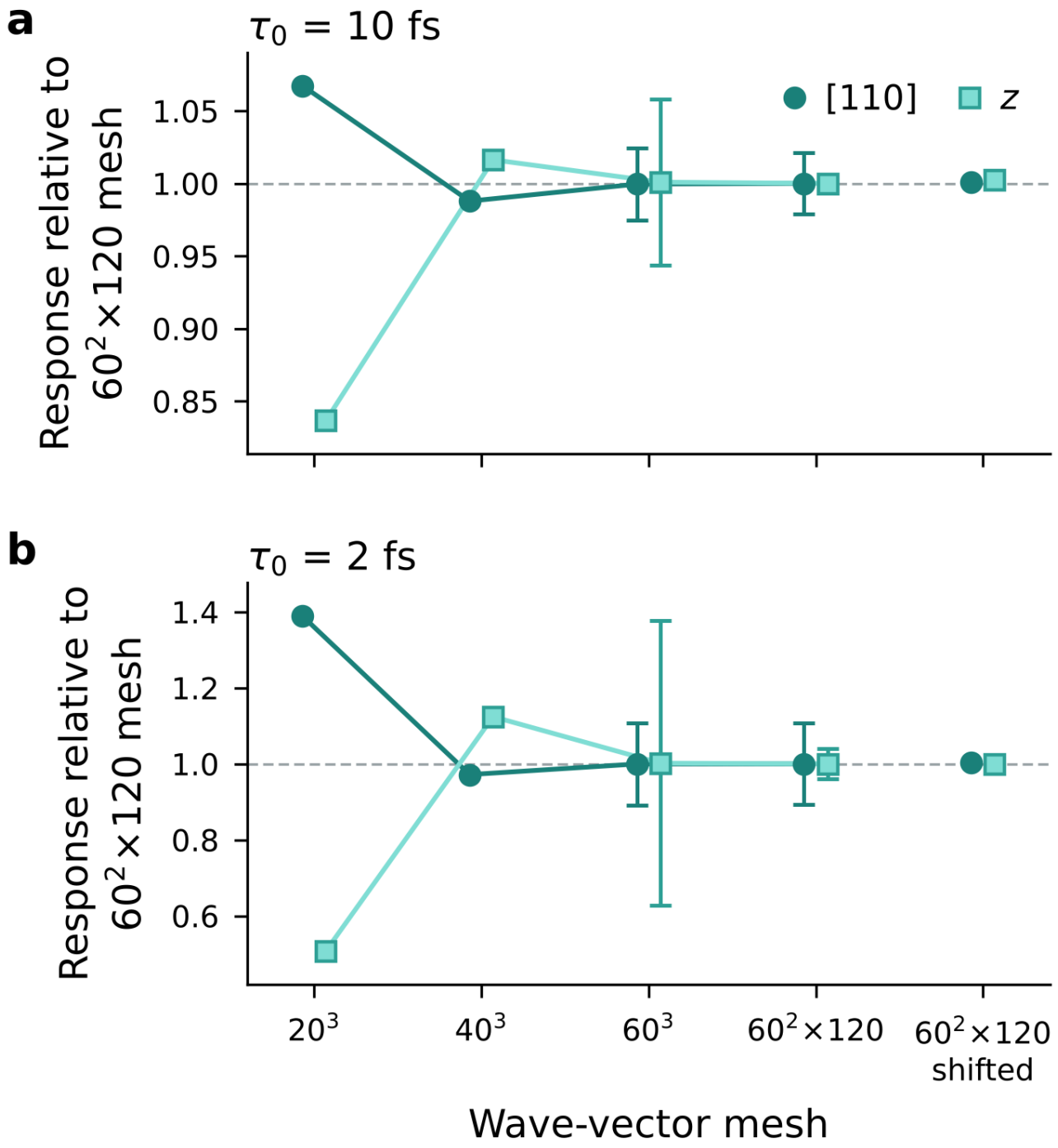

FIG. S2. Convergence of the handedness-odd response at 3.50 eV and 0.020 Å with the wave-vector mesh, for (a) $\tau_0 = 10$ fs and (b) $\tau_0 = 2$ fs. Each component is divided by its value on the $60 \times 60 \times 120$ mesh (Table S2). Bars give the relative standard deviation among the eight shifted submeshes that compose the $60 \times 60 \times 60$ and $60 \times 60 \times 120$ meshes. The last point corresponds to the $60 \times 60 \times 120$ mesh displaced by half a grid spacing along both transverse directions.

Between the $40 \times 40 \times 40$ and $60 \times 60 \times 60$ meshes, the response changes by 1.2 % along $[110]$ and 1.5 % along $z$ for $\tau_0 = 10$ fs, and by 2.8 % along $[110]$ for $\tau_0 = 2$ fs. The $z$ component for $\tau_0 = 2$ fs is the quantity most sensitive to the mesh. All eight shifted meshes give the same sign for both components and relaxation times. Refining the mesh from $60 \times 60 \times 60$ to $60 \times 60 \times 120$ changes both components by less than 0.18 % at both relaxation times. Over the eight shifted $30 \times 30 \times 60$ meshes, the relative standard deviation is below 4 % for both components and relaxation times, except the $[110]$ component at 2 fs, for which it is 10.7 %. Grouping the shifted meshes by the parity of $i_x + i_y$ gives two halves whose values of this component differ from their mean by 0.26 %.

**Displaced mesh.** To assess the sensitivity to the origin of the transverse sampling, we evaluated the response on a $60 \times 60 \times 120$ mesh displaced by half a grid spacing along both transverse directions.

None of its 432,000 wave vectors coincides with those of the undisplaced mesh. Both components keep their signs at both relaxation times. The relative differences between the two meshes are 0.29 % along $[110]$ and 0.037 % along $z$ at 2 fs, and 0.090 % and 0.26 % at 10 fs. The ratio $\left|J_z/J_{[110]}\right|$ is 0.58 at 2 fs and 0.82 at 10 fs on both meshes. On the displaced mesh, the selected wave vectors were refined adaptively to order 15 with 320 continuation steps. Raising the order from 15 to 17 at these wave vectors changes the integrated response by less than $10^{-5}$ % for both components and relaxation times.

**Floquet truncation on the dense mesh.** The production calculations on the $60 \times 60 \times 60$ mesh use an adaptive truncation order between 9 and 17. Raising the order from 15 to 17 (31 to 35 replicas) changes the integrated response by less than $10^{-5}$ %. One pair of wave vectors related by time reversal, $\mathbf{k} = (28,39,53)/60$ and $-\mathbf{k}$, required a separate continuation at the higher orders, and its recovered contribution changes the integrated response by less than $10^{-12}$ %. To assess the adaptive protocol independently, 25,198 representative wave vectors were evaluated at order 15 with 320 continuation steps. They comprise 19,054 deterministically selected and 6,144 sampled wave vectors. The estimated relative corrections to the integrated response are below $2 \times 10^{-4}$ % for both components and relaxation times, with standard errors of the sampled part below $10^{-4}$ %. On the complete $12 \times 12 \times 12$, $20 \times 20 \times 20$ and $30 \times 30 \times 30$ submeshes, raising the minimum order to 15 changes the integrated response by less than 0.002 %. With the estimated correction, the $z$ component at $\tau_0 = 2$ fs on the $60 \times 60 \times 60$ mesh remains $-1.23 \times 10^{-7}$ $Å^{-3}$ $eV^{-1}$, so its sign is unchanged. At $\tau_0 = 2$ fs, the $z$ component changes sign between the $20 \times 20 \times 20$ and $24 \times 24 \times 24$ direct PAW meshes. On the latter mesh it is $+2.53 \times 10^{-8}$ $Å^{-3}$ $eV^{-1}$ with fourteen bands, $+2.60 \times 10^{-8}$ $Å^{-3}$ $eV^{-1}$ with twelve bands and $+2.64 \times 10^{-8}$ $Å^{-3}$ $eV^{-1}$ with the interpolated operators. The agreement among the three calculations attributes the sign sensitivity of this component primarily to Brillouin-zone sampling, and the denser meshes of Table S2 give a negative value.

**Dependence on the relaxation time.** The spectra on the $16 \times 16 \times 16$ and $20 \times 20 \times 20$ PAW meshes were also evaluated for $\tau_0 = 2$ fs. Between 3.49 and 3.65 eV, both components are negative on these two meshes for the two relaxation times. At 3.50 eV and $\tau_0 = 2$ fs, the $[110]$ component is $-0.47 \times 10^{-6}$, $-0.30 \times 10^{-6}$ and $-0.37 \times 10^{-6}$ $Å^{-3}$ $eV^{-1}$ on the $16 \times 16 \times 16$, $20 \times 20 \times 20$ and $24 \times 24 \times 24$ meshes. Some zero crossings of the spectra shift with the relaxation time.

On the $60 \times 60 \times 120$ mesh, the response at 3.50 eV was evaluated for 14 relaxation times between 0.5 and 20 fs (Fig. S3). Both components are negative at all of them, on the full mesh and on each of its eight shifted submeshes. Their magnitudes grow monotonically with $\tau_0$, from $-0.15 \times 10^{-6}$ to $-1.17 \times 10^{-6}$ $Å^{-3}$ $eV^{-1}$ along $[110]$ and from $-0.09 \times 10^{-6}$ to $-1.12 \times 10^{-6}$ $Å^{-3}$ $eV^{-1}$ along $z$. Between 2 and 10 fs, the response increases by factors of 4.46 and 6.30, respectively. To trace this increase, we separated the contributions to Eq. (7) from the diagonal and off-diagonal elements of the static harmonic of the density matrix ($\ell = 0$) and grouped all contributions from the harmonics with $\ell \neq 0$. The static diagonal term of $\mathcal{I}_{odd}$ is independent of $\tau_0$ and amounts to $-0.67 \times 10^{-6}$ $Å^{-3}$ $eV^{-1}$ along $[110]$ and to $-0.91 \times 10^{-6}$ $Å^{-3}$ $eV^{-1}$ along $z$. At 2 fs, the remaining terms cancel 68.3 % of it along $[110]$ and 86.5 % along $z$. At 10 fs, they add 41.4 % to it along $[110]$ and cancel 15.0 % along $z$. Terms with quasienergy detunings between 65.8 and 329.1 meV, the values of $\hbar/\tau_0$ at 10 and 2 fs, carry 93.3 % of the change between the two relaxation times along $[110]$ and 82.5 % along $z$ [Fig. S3(b)].

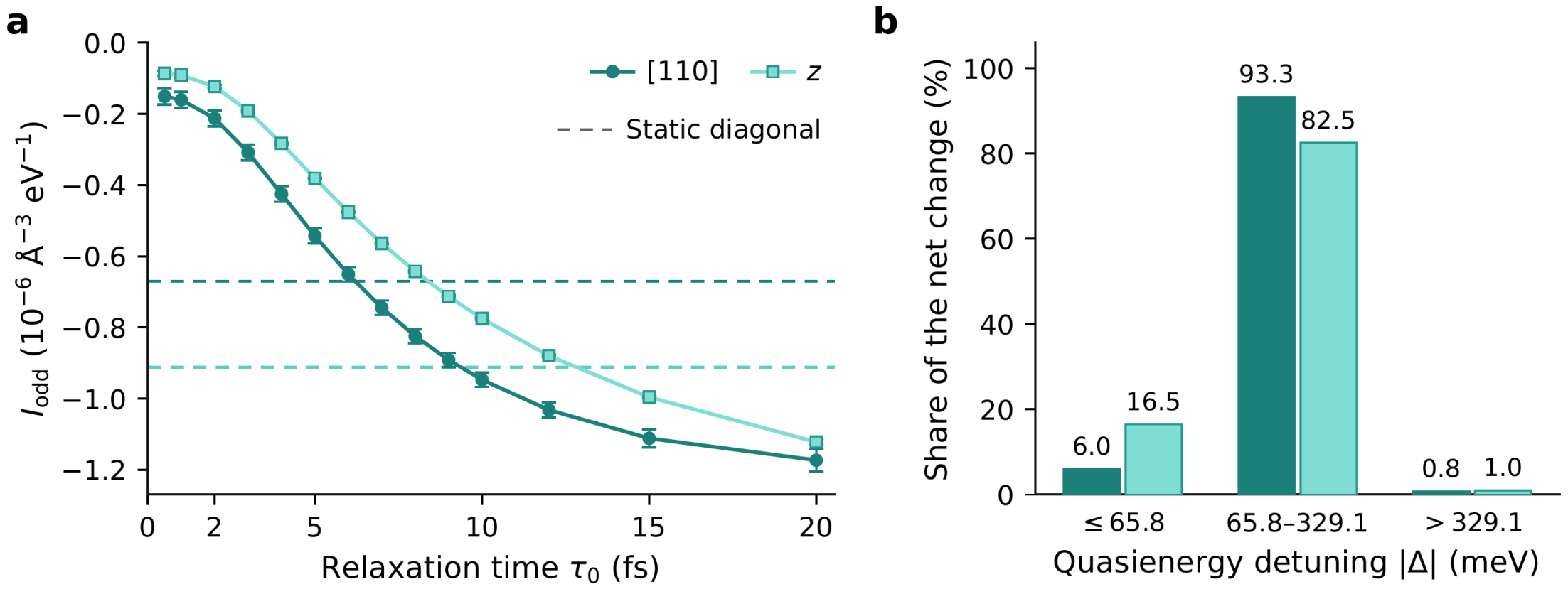

FIG. S3. Dependence of the handedness-odd response on the relaxation time at 3.50 eV and 0.020 Å on the $60 \times 60 \times 120$ mesh. (a) Response as a function of $\tau_0$. Bars give the standard deviation among the eight shifted submeshes, and dashed lines the static diagonal term of each component. (b) Share of the change of the response between 2 and 10 fs carried by terms in three intervals of the quasienergy detuning $|\Delta|$.

## S9. Estimate of the current density

The equilibrium shift-current tensor was calculated in the independent-particle approximation with the Wannier interpolation method of Ibañez-Azpiroz, Tsirkin, and Souza [21], as implemented in postw90 (Wannier90 v3.1.0 [37]). The PBEsol Bloch states on an $8 \times 8 \times 8$ mesh were represented by 40 Wannier functions spanning the 40 bands supplied to Wannier90. The response was integrated on a $48 \times 48 \times 48$ mesh and contracted with the probe polarization along $[1\bar{1}0]$: each Cartesian output is $(\sigma_{axx} + \sigma_{ayy})/2 - \sigma_{axy}$, and the $[110]$ component is $(x + y)/\sqrt{2}$. Two initializations of the Wannier functions were used, random projections and the selected columns of the density matrix [22]. At 3.50 eV, the $[110]$ component is $+2.34 \times 10^{-6}$ $A/V^2$ with the first and $+2.06 \times 10^{-6}$ $A/V^2$ with the second. A $6 \times 6 \times 6$ mesh gives $+2.28 \times 10^{-6}$ $A/V^2$.

The handedness-odd response is converted into an effective conductivity with the same units,

$$\sigma_{odd}^{eff} = -\frac{2\pi e^3 \tau_0}{\hbar V_{cell}\, \omega^2} \left(\frac{\hbar}{m_e}\right)^3 \mathcal{I}_{odd}, \qquad \text{(S15)}$$

where $e > 0$ is the elementary charge, $\hbar\omega$ is the probe energy, $V_{cell}$ is the cell volume and $\mathcal{I}_{odd}$ is expressed in $m^{-3}$ $J^{-1}$. The factor $(\hbar/m_e)^3$ converts the two optical matrix elements and the velocity operator from the convention $i\nabla$. The current density is $J = 2\sigma^{eff}|E|^2$, and the factor of 2 in this definition cancels the spin degeneracy. For a probe energy of 3.50 eV, $\tau_0 = 10$ fs and a cell volume of 64.27 $Å^3$, Eq. (S15) gives $\sigma_{odd}^{eff} = -0.0131\, \mathcal{I}_{odd}$, with $\mathcal{I}_{odd}$ in $Å^{-3}$ $eV^{-1}$ and $\sigma_{odd}^{eff}$ in $A/V^2$. We use the sign convention of the postw90 output for both coefficients. Expressing both as conventional charge currents reverses their signs and leaves their ratio unchanged. The ratio compares two independent-particle PBEsol responses at the same probe energy, and the difference between the two senses of rotation is twice the handedness-odd component. For $g = +1$, an amplitude of 0.020 Å per pattern, a probe energy of 3.50 eV and $\tau_0 = 10$ fs, the $60 \times 60 \times 120$ mesh gives $+1.24 \times 10^{-8}$ $A/V^2$ along $[110]$. For the mode orientations of Fig. 1, the estimate along $[110]$ therefore has the sign of the equilibrium shift current. It amounts to 0.53 % and 0.60 % of the equilibrium value for the two initializations, so the currents for the two senses of rotation differ by 1.06–1.20 % of it. As an independent check, the $16 \times 16 \times 16$, $20 \times 20 \times 20$ and $24 \times 24 \times 24$ PAW meshes give $+1.39 \times 10^{-8}$, $+1.33 \times 10^{-8}$ and $+1.39 \times 10^{-8}$ $A/V^2$, between 0.57 % and 0.67 % of the equilibrium value. Along $z$, the equilibrium component is negative for the three calculations, with values between $-0.08 \times 10^{-6}$ and $-0.41 \times 10^{-6}$ $A/V^2$, and for $\tau_0 = 10$ fs the estimate has the opposite sign. The percentages were computed with unrounded values. The estimate depends on the assumed relaxation time through the prefactor of Eq. (S15) and through $\mathcal{I}_{odd}$. For $\tau_0 = 2$ fs, the $60 \times 60 \times 120$ mesh gives 0.024 % and 0.027 % of the equilibrium shift current along $[110]$, and the three PAW meshes give between 0.03 % and 0.06 %.

# S10. Quasiparticle and Bethe–Salpeter calculations

**Quasiparticle energies.** The $G_0W_0$ calculation was performed with GPAW [40, 41] on top of PBEsol. It takes the relaxed structure without symmetrization, a $6 \times 6 \times 6$ mesh and PAW datasets with the same 40 valence electrons, so that the band indices of the two codes coincide. The plane-wave cutoff is 700 eV and the ground state includes 800 bands. The response function and the screened interaction were evaluated with full frequency dependence at a cutoff of 150 eV with 270 bands. The remaining cutoff dependence was estimated with the plasmon-pole approximation for bands 20 and 21 at Γ, R, X and M. Calculations at 150, 200 and 250 eV were extrapolated to infinite cutoff, and the difference with respect to 150 eV was averaged over the four wave vectors. The average of band 20, 0.305 eV, lowers the full-frequency energies of the valence bands 12–20, and that of band 21, 0.124 eV, lowers those of the conduction bands 21–25. The standard deviation over the four wave vectors is 0.004 eV for band 20 and 0.018 eV for band 21. For each band and wave vector, the correction is the difference between the quasiparticle and the PBEsol energies of GPAW, and it is added to the corresponding VASP energy. The band-resolved corrections were transferred from the $6 \times 6 \times 6$ grid to the target meshes by periodic trilinear interpolation. On the $24 \times 24 \times 24$ mesh, the corrections of consecutive bands closer than 10 meV in PBEsol were then averaged, separately for the valence and conduction manifolds. After alignment, the PBEsol energies of the two codes agree to within 0.11 eV.

The corrections open the indirect gap from 2.28 to 4.57 eV. On the $20 \times 20 \times 20$ mesh, the smallest sampled direct quasiparticle gap is 4.882 eV at $\pm(1,-1,0)/20$, 12.3 meV below the gap at Γ. The valence bands 12–20 move down by 0.60–0.96 eV and the conduction bands 21–23 move up by 1.45–1.69 eV, while bands 24 and 25 receive as little as 0.70 eV near R. The corrections depend on band and wave vector. For the transitions from band 17 to bands 21 and 22, the correction varies between 2.31 and 2.52 eV over the mesh, a range larger than the optical broadening. On the $6 \times 6 \times 6$ mesh, the corrections of bands 21 and 22 differ from each other by 16 meV in median absolute value, comparable to $\hbar\Omega = 21.34$ meV, and by up to 77 meV. The corrections are applied band by band at each $\mathbf{k}$.

**Comparison with earlier calculations and with experiment.** The increase of the direct gap, 2.24 eV, is close to the 2.05 and 2.19 eV reported for the cubic and tetragonal phases [23] and to the 1.93 eV of an all-electron $G_0W_0$ calculation for the tetragonal phase that also starts from PBEsol [24]. The corrected gap lies above the optical gap. Optical absorption in the tetragonal phase gives room-temperature gaps of 3.38 and 3.27 eV for light polarized parallel and perpendicular to the polar axis, and in the cubic phase the gap decreases with temperature at a rate of $4.5 \times 10^{-4}$ eV/K [25]. From these data, Ref. [36] estimates an optical gap of 3.4 eV at 0 K. Three effects outside these quasiparticle energies can bring the calculated gap closer to the optical gap. First, optical measurements probe the excitonic gap. The Bethe–Salpeter calculation described below gives a binding energy of 0.30 eV for the lowest exciton of the present structure, and excitonic shifts of 0.3–0.5 eV at the absorption onset were reported for the cubic and tetragonal phases [23, 24]. Second, the lattice polarization contributes to the screening in polar insulators and lowers their gap [26]. For $SrTiO_3$ a polaron estimate gives a reduction of 0.4 eV [27]. Third, PAW datasets that do not conserve the norm of the $d$ partial waves are less accurate for $d$-derived conduction states [28, 29]. In a test at Γ and R, replacing the Ti and O datasets by norm-conserving pseudopotentials, with the PAW dataset kept for Ba, lowered the gap correction by 0.27–0.31 eV, which would bring it close to the all-electron value. The test was performed with PBE and the plasmon-pole approximation at a cutoff of 150 eV, without extrapolation.

**Response with quasiparticle energies.** The response of Eqs. (6)–(8) was evaluated on the $16 \times 16 \times 16$, $20 \times 20 \times 20$ and $24 \times 24 \times 24$ PAW meshes with the corrected energies of the active bands, for an amplitude of 0.020 Å and $\tau_0 = 10$ fs. The vertices of Eqs. (3) and (4) are kept at the DFT level. At 3.50 eV no transition is resonant and the response is negligible. The displacement of 2.32 eV between the two spectra of Fig. 4 is 0.08 eV larger than the increase of the direct gap at Γ. The $[110]$ component reaches a minimum of $-1.18 \times 10^{-6}$ $Å^{-3}$ $eV^{-1}$ at 5.88 eV on the $16 \times 16 \times 16$ mesh and of $-1.26 \times 10^{-6}$ $Å^{-3}$ $eV^{-1}$ at 5.90 eV on the $20 \times 20 \times 20$ mesh. On the $24 \times 24 \times 24$ mesh, it reaches $-1.22 \times 10^{-6}$ $Å^{-3}$ $eV^{-1}$ at 5.89 eV. On this mesh, the Floquet truncation of the quasiparticle spectrum was tested as for the PBEsol spectrum. Between 19 and 23 replicas, the spectrum changes by less than 0.008 % of its peak magnitude, and between 23 and 27 replicas by less than $10^{-6}$ %. The check was extended to pairs with a candidate exchange of Floquet character. Of the 455 pairs examined, four exceed the first threshold above and none the second. We monitored adjacent branches separated by less than 2 meV and examined sampled minima of at most 100 µeV. For a minimum sampled at $A_0$, we compared the two states at the points nearest to $A_0 \pm 0.0005$ Å and refined the candidates with 27 replicas. For each of the partners $(\mathbf{k}, g)$ and $(-\mathbf{k}, -g)$, we required an interior minimum, an interchange of dominant band labels and both squared cross-overlaps above 0.5. Grouping common replica shifts and time-reversed partners gives 617 exchanges at 307 pairs of wave vectors, 480 in the valence and 137 in the conduction manifold. In 388 of them, both partners have a minimum splitting of at least 1 neV, so the branches undergo an avoided crossing. This threshold summarizes the distribution of splittings, and the remaining 229 lie below it. At $(4,20,13)/24$, the same bands 18 and 20 as on the $16 \times 16 \times 16$ mesh reach a minimum separation of 0.517 µeV at 0.00917 Å. At $(23,21,2)/24$, bands 21 and 23 reach 0.199 µeV at 0.01884 Å (Fig. S4). On this mesh, the amplitude $A^*$ of the minimum was refined with 43 replicas by Brent’s method, as the zero of the derivative of the squared splitting with a change of sign from negative to positive. At $A^*$, the splittings obtained with 35 and 51 replicas differ by at most $3.2 \times 10^{-8}$ µeV. For the $16 \times 16 \times 16$ example, the splitting was minimized directly with 35 replicas within 0.00025 Å of 0.01447 Å. All profiles in Fig. S4 use 35 replicas. At 5.82 eV, which corresponds to the probe energy of 3.50 eV in the displaced PBEsol spectrum, the quasiparticle response on this mesh is 26 % smaller along $[110]$ and 23 % smaller along $z$. With twelve bands, the interpolated operators reproduce the direct fourteen-band quasiparticle response at 5.82 eV to within 0.6 % along $[110]$ and 0.91 % along $z$, and between 5.05 and 6.20 eV to within 3.3 % of the peak magnitude of each component.

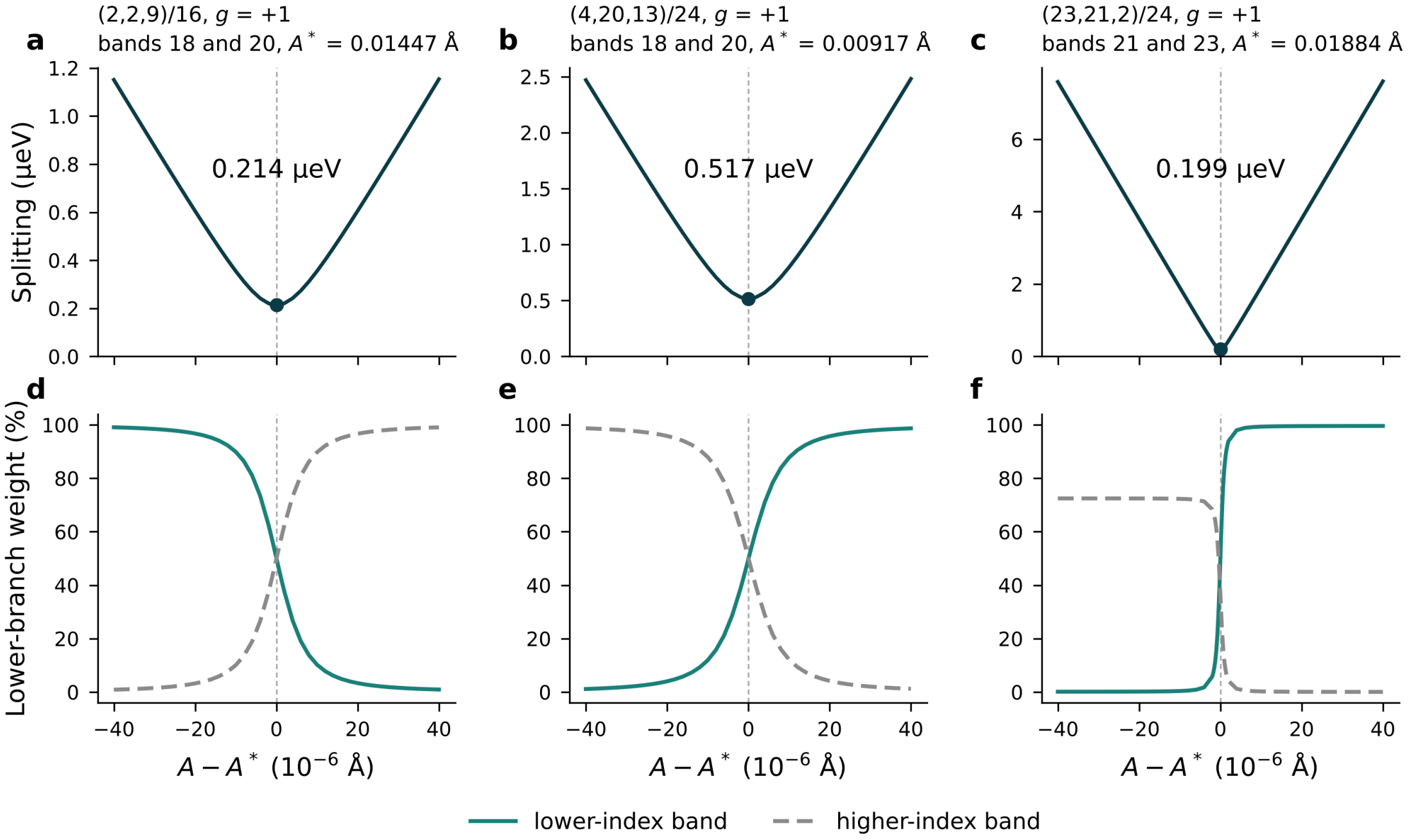

FIG. S4. Exchange of character between Floquet branches with $G_0W_0$ energies, DFT vertices, 14 PAW bands and 35 replicas, for patterns in quadrature. (a)–(c) Splitting between the two branches as a function of the amplitude, measured from the amplitude $A^*$ of the minimum splitting, at $(2,2,9)/16$, $(4,20,13)/24$ and $(23,21,2)/24$, for $g = +1$. (d)–(f) Weight of each band in the lower branch, summed over replicas. At $(23,21,2)/24$, other bands also contribute to the lower branch, so the two weights do not add up to 100 %.

With the quasiparticle energies, two Floquet branches of the valence manifold approach each other at the pair of wave vectors $(2,2,9)/16$ and $(14,14,7)/16$. With 23 or more replicas, their minimum separation is 0.214 μeV at an amplitude of 0.01447 Å, where bands 18 and 20 exchange their character. The continuation of Sec. S6 follows the states through this avoided crossing. Near 6.14 eV the $16 \times 16 \times 16$ and $20 \times 20 \times 20$ meshes differ: both components are positive on the $16 \times 16 \times 16$ mesh and negative on the $20 \times 20 \times 20$ mesh. The comparison between the corrected and the displaced spectra is therefore restricted to the interval between 5.20 and 5.95 eV.

**Bethe–Salpeter calculation.** Electron–hole effects on the equilibrium absorption were evaluated with GPAW by solving the Bethe–Salpeter equation in the Tamm–Dancoff approximation for the probe polarization $[1\bar{1}0]$. With the quasiparticle energies of bands 12–25 on the $6 \times 6 \times 6$ mesh, the exciton binding energy is 0.35 eV. The dependence on the $\mathbf{k}$ mesh was obtained with three valence and three conduction bands and a rigid shift of 2.24 eV, which reproduces that binding energy to within 10 meV on the $6 \times 6 \times 6$ mesh. The binding energy decreases to 0.29 eV on the $12 \times 12 \times 12$ mesh and changes by 2 meV between the two densest meshes. Raising the cutoff of the screened interaction from 50 to 75 eV changes it by less than 3 meV. We add the change between the $6 \times 6 \times 6$ and $12 \times 12 \times 12$ meshes, computed with the reduced and rigidly shifted model, to each $6 \times 6 \times 6$ result. This places the lowest exciton at $4.556 + (4.617 - 4.567) \approx 4.61$ eV, 0.298 eV below the direct quasiparticle gap of GPAW at $\Gamma$, 4.905 eV. This gap is 11 meV larger than the value obtained by adding the corrections to the VASP energies. This state is nearly dark for the probe polarization. The first exciton whose optical weight exceeds $10^{-3}$ of the maximum lies at $4.580 + (4.646 - 4.589) \approx 4.64$ eV, 0.268 eV below the GPAW gap. The screened interaction contains only the electronic contribution to the screening, and including the lattice screening is expected to reduce the binding energy. The interval between 5.78 and 6.06 eV lies more than 1.1 eV above this absorption edge.